\documentclass[journal,onecolumn]{IEEEtran}
\usepackage[T1]{fontenc}
\usepackage{amsmath,amssymb,bm}
\usepackage{cite}
\usepackage{color}
\newif\ifshowchanges
\showchangesfalse
\ifshowchanges
  \usepackage[normalem]{ulem}
  \newcommand{\revadd}[1]{\textcolor{blue}{#1}}
  \newcommand{\revdel}[1]{\textcolor{red}{\sout{#1}}}
  
\else
  \newcommand{\revadd}[1]{#1}
  \newcommand{\revdel}[1]{}
  
\fi
\usepackage{comment}
\usepackage{algorithm,algpseudocode,needspace}
\algrenewcommand\algorithmicrequire{\textbf{Input}}
\algrenewcommand\algorithmicensure{\textbf{Output}}
\usepackage[hidelinks]{hyperref}
\ifdefined\AddToHook
  \AddToHook{cmd/@begintheorem/after}{\phantomsection}
  \AddToHook{cmd/@opargbegintheorem/after}{\phantomsection}
\fi
\allowdisplaybreaks[2]
\newtheorem{informaltheorem}{Main Theorem}

\newtheorem{theorem}{Theorem}
\newtheorem{definition}[theorem]{Definition}
\newtheorem{lemma}[theorem]{Lemma}

\newtheorem{corollary}[theorem]{Corollary}
\newtheorem{remark}{Remark}
\newtheorem{observation}{Observation}
\newtheorem{construction}[theorem]{Construction}
\newcommand{\ind}[1]{\mathbf1_{\{#1\}}}

\begin{document}

\title{Two-Edit Correcting Codes Approaching the GV Bound with Linear-Time Encoding and Decoding}
\author{Yuling~Li, Yubo~Sun, Zuo~Ye, Gennian~Ge%
    \thanks{This work was supported in part by the National Key Research and Development Program of China under Grant 2025YFC3409900, in part by the National Natural Science Foundation of China under Grant 12231014, in part by Beijing Scholars Program, in part by the Postdoctoral Fellowship Program and China Postdoctoral Science Foundation under Grant Number BX2026006, and in part by the China Postdoctoral Science Foundation under Grants 2026M802862 and 2026M802863. ({\em Corresponding author: Gennian Ge.})}		\thanks{Yuling Li and Gennian Ge are with the School of Mathematical Sciences, Capital Normal University, Beijing 100048, China (e-mail: \href{mailto:2240501022@cnu.edu.cn}{\texttt{2240501022@cnu.edu.cn}}; \href{mailto:gnge@zju.edu.cn}{\texttt{gnge@zju.edu.cn}}).}
    \thanks{Yubo Sun and Zuo Ye are with the State Key Laboratory of Integrated Services Networks, Xidian University, Xi'an 710071, China, and with the Institute of Mathematics and Interdisciplinary Sciences, Xidian University, Xi'an 710126, China (e-mail: \href{mailto:sunyubo@xidian.edu.cn}{\texttt{sunyubo@xidian.edu.cn}}; \href{mailto:yezuo@xidian.edu.cn}{\texttt{yezuo@xidian.edu.cn}}).}
    }
\maketitle

\begin{abstract}
We construct binary codes of length $n$ capable of correcting any combination of at most two insertions, deletions, and substitutions. Our codes have $4\log_2 n + O(\log\log n)$ bits of redundancy, matching the leading term of the classical Gilbert--Varshamov (GV) existence bound.
Three concurrent works
achieve this leading term with polynomial-time encoding and
decoding. Our construction, developed independently of these works, admits deterministic linear-time encoding and unique decoding.
\end{abstract}


{
\section{Introduction}\label{sec:intro}

Insertions, deletions, and substitutions may occur during the synthesis
and sequencing of DNA strands \cite{organick2018,heckel2019,dnaend}. An \emph{edit} refers to an insertion, a deletion, or a substitution. A code is called a \emph{$t$-edit correcting
code} if it can correct any combination of these three types of errors,
provided that the total number of errors is at most $t$. In this paper,
we are interested in constructing binary two-edit correcting codes of
length $n$ with low redundancy and linear-time encoding and decoding.

\subsection{Correcting a Single Edit}

Since a $q$-ary single-edit correcting code must correct a single substitution, by the sphere-packing bound for single-substitution correcting codes, a $q$-ary single-edit
correcting code of length $n$ requires at least $\log(1+n(q-1))$
bits of redundancy.

The Varshamov--Tenengolts (VT) codes were originally introduced to correct a single asymmetric error \cite{vt1965}. In 1966, Levenshtein \cite{levenshtein1966} showed that the binary VT codes
are also capable of correcting a single deletion or insertion.
Furthermore, by changing the modulus of the VT syndrome from $n+1$
to $2n$, he obtained binary single-edit correcting codes with at
most $\log(2n)$ bits of redundancy, within one bit of the above
lower bound. Subsequently, Abdel-Ghaffar and Ferreira~\cite{vtencoder}
developed a systematic encoder for the VT codes, and Saowapa\revadd{, Kaneko, and Fujiwara}~\cite{saowapa1999} developed one for
Levenshtein's codes.

For nonbinary alphabets, Tenengolts \cite{tenengolts1984}
constructed $q$-ary single-deletion correcting codes with
$\log n+O_q(1)$ bits of redundancy. By applying VT syndromes to
differential sequences, Nguyen\revadd{, Cai, and Siegel}~\cite{nguyencaissiegel}
obtained $q$-ary single-deletion correcting codes with at most
$\lceil\log_q n\rceil+1$ redundant symbols and linear-time
encoding and decoding algorithms.

For the correction of a single edit over the quaternary alphabet,
Cai\revadd{, Chee, Gabrys, Kiah, and Nguyen}~\cite{cai_single_edit} constructed codes with
$\log n+O(\log\log n)$ bits of redundancy and a linear-time
encoding algorithm. By employing weighted VT sketches, Gabrys\revadd{, Guruswami, Ribeiro, and Wu}~\cite{gabrys} achieved the same redundancy bound with
linear-time encoding and decoding algorithms. For any fixed $q\ge4$ that is a power of two, Sun and Ge
\cite{sunWeighted2025} employed the weighted-summation VT sketch
to construct $q$-ary single-edit correcting codes with
$\log n+\log\log n+O_q(1)$ bits of redundancy. Utilizing a balanced unary transformation, Nguyen\revadd{, Siegel, Cai, and Chee}~\cite{nguyenISIT2026} obtained $q$-ary single-edit correcting
codes with $\log n+2\log\log n+O_q(1)$ bits of redundancy.

In view of Levenshtein's result for the binary alphabet in 1966,
it is natural to ask whether $\log n+O_q(1)$ bits of redundancy
suffice to correct a single edit for any fixed $q\ge2$.
This longstanding open problem was recently settled by Ye\revadd{, Sun, and Ge}~\cite{yeSunGe2026}, who gave the first
construction of single-edit correcting codes attaining the
sphere-packing bound on redundancy up to an additive constant
for every fixed alphabet size.

\subsection{Correcting Multiple Edits}

It is well known that a code capable of correcting $t$ deletions
can also correct any combination of at most $t$ deletions and
insertions \cite{levenshtein1966}. Consequently, in the absence
of substitutions, it suffices to consider the correction of
$t$ deletions. For any fixed $t$, Levenshtein \cite{levenshtein1966}
showed that the minimum redundancy of binary $t$-deletion correcting
codes lies between $t\log n-O_t(1)$ and $2t\log n+O_t(1)$ bits. Here the upper bound corresponds to the classical Gilbert--Varshamov (GV) existence bound. For $t\ge2$, Alon\revadd{, Bourla, Graham, He, and Kravitz}~\cite{alon2024} improved the GV existence bound to $2t\log n-\log\log n+O_t(1)$ bits. Recently, \revadd{En Gad}~\cite{engad} further improved this existence bound to
$(2t-1)\log n+\revadd{O_t}(\log\log n)$ bits. As for explicit
constructions, Brakensiek\revadd{, Guruswami, and Zbarsky}~\cite{bgz} constructed binary
$t$-deletion correcting codes with $O_t(\log n)$ bits of redundancy
and efficient encoding and decoding algorithms. 
Sima and Bruck \cite{simaBruck2021} obtained a redundancy of
$8t\log n+o(\log n)$ bits. Subsequently, Sima, Gabrys, and Bruck~\cite{sgbsys} employed
the syndrome compression technique to construct binary
$t$-deletion correcting codes with $4t\log n+o(\log n)$ bits
of redundancy.
Song\revadd{, Polyanskii, Cai, and He}~\cite{song} incorporated a precoding step into this technique and obtained
codes with $(4t-1)\log n+o(\log n)$ bits of redundancy.

Of particular interest to us is the case where $t=2$.
For binary two-deletion correcting codes, Gabrys and
Sala~\cite{gs2d} obtained a redundancy of $(8+o(1))\log n$ bits,
and Sima\revadd{, Raviv, and Bruck}~\cite{srb2d} obtained a redundancy of
$(7+o(1))\log n$ bits. A notable result in this direction is due to
Guruswami and H{\aa}stad \cite{gh}, who reduced the redundancy to
$4\log n+O(\log\log n)$ bits and provided a linear-time decoding
algorithm. For any fixed even $q>2$, Song and Cai~\cite{songCai2023}
constructed $q$-ary two-deletion correcting codes with
$5\log n+O_q(\log\log n)$ bits of redundancy. For any fixed
$q\ge3$, two different constructions attaining the same redundancy
bound were given by Liu\revadd{, Tjuawinata, and Xing}~\cite{liu2d} and by
Ye\revadd{, Sun, Yu, Ge, and Elishco}~\cite{yeSunYuGeElishco2026}.

For the correction of a single deletion in combination with a
single substitution, Smagloy\revadd{, Welter, Wachter-Zeh, and Yaakobi}~\cite{smagloy} constructed binary codes with at most
$6\log n+8$ bits of redundancy. Song\revadd{, Polyanskii, Cai, and He}~\cite{song} \revadd{improved} the redundancy to $6\log n+5$ bits. Sun and Ge
\cite{sunge} further reduced the redundancy to
$4\log n+O(\log\log n)$ bits, matching the result of Guruswami
and H{\aa}stad \cite{gh} for two deletions. For more results on the
correction of multiple deletions and substitutions, we refer the
reader to \cite{song,partition}.

The above two problems are closely related to that of correcting
two edits. Specifically, Sun and Ge \cite{sunge} showed
that a binary code is capable of correcting two edits if and only
if it can separately correct two deletions, a single deletion
together with at most one substitution, and up to two substitutions.
By combining their constructions for the above
three types of errors, Sun and Ge \cite{sunge} obtained
binary two-edit correcting codes with $6\log n+O(\log\log n)$ bits
of redundancy.
Pi and Zhang \cite{PiZhang2025} further reduced the lower-order
term to a constant, obtaining a redundancy of at most $6\log n+8$ bits.

For any fixed even $q$, by
interleaving binary two-edit correcting codes, Han\revadd{, Dang, Mu, and Jiao}~\cite{hanISIT2026} constructed two families of $q$-ary two-edit
correcting codes with $6\lceil\log_2 q\rceil\log n+O_q(\log\log n)$ and
$\lceil\log_2 q\rceil(6\log n+8)$ bits of redundancy, respectively. For arbitrary
fixed $q\ge2$ and $t\ge1$, Li\revadd{, Gabrys, and Farnoud}~\cite{liGraph2025}
employed distributed graph coloring to construct $q$-ary $t$-edit
correcting codes with $4t\log n+O_{q,t}(\log\log n)$ bits of
redundancy, which amounts to $8\log n+O_q(\log\log n)$ bits for
$t=2$.

For any fixed number $t$ of edits,
three concurrent works give explicit constructions that attain
the leading term of the classical GV bound. Specifically, Gabrys\revadd{, Singhvi, and Yaakobi}~\cite{GabrysSinghviYaakobi2026} constructed binary $t$-edit correcting
codes with $2t\log n+O_t(1)$ bits of redundancy. By employing a
multicoloring technique, Xie and Chen \cite{XieChen2026} constructed
$q$-ary $t$-edit correcting codes with $2t\log n+O_{q,t}(\log\log n)$
bits of redundancy for any fixed $q\ge2$.
Bui\revadd{, Wang, Hagiwara, and Vu}~\cite{BuiEtAl2026} constructed binary codes capable of correcting
any combination of at most $t$ insertions, deletions, substitutions,
and adjacent transpositions with
$2t\log n+2t\log\log n+O_t(\log\log\log n)$ bits of redundancy. All three
constructions admit deterministic polynomial-time encoding and
decoding algorithms.
We developed our construction for two edits and its linear-time
encoding and decoding algorithms independently of these three works.

\subsection{The Two-Edit Problem and Our Main Result}

It is worth noting that $4\log n+O(\log\log n)$ bits of redundancy
suffice for both two-deletion correction \cite{gh} and two-edit
correction \cite{GabrysSinghviYaakobi2026,XieChen2026} over the
binary alphabet. However, while the two-deletion correcting codes
in \cite{gh} admit a linear-time decoding algorithm, the decoding
algorithms in \cite{GabrysSinghviYaakobi2026,XieChen2026} enumerate
all sequences of length $n$ within edit distance two of the received
sequence. In particular, when the received sequence is of length
$n$, two substitutions alone give rise to $\binom{n}{2}$ distinct
candidates. We ask the following question.

\emph{Is it possible to construct binary two-edit correcting codes
with $4\log n+O(\log\log n)$ bits of redundancy and linear-time
encoding and unique decoding algorithms?}

In this paper, we answer the above question in the affirmative.
The formal statements for encoding and decoding are given in
Theorems~\ref{the:enc} and~\ref{the:main}, respectively.
Let $\Sigma=\{0,1\}$.

\begin{informaltheorem}
For every sufficiently large integer $n$, there exist a positive
integer $K$ satisfying $n-K=4\log n+13\log\log n+O(1)$, an injective
encoder $\operatorname{Enc}:\Sigma^K\to\Sigma^n$, and a decoder
$\operatorname{Dec}$ such that $\operatorname{Dec}(\bm y')=\bm u$
for every $\bm u\in\Sigma^K$ and every sequence $\bm y'$ obtained
from $\operatorname{Enc}(\bm u)$ by at most two edits. Both the encoder and the decoder are deterministic and run in
$O(n)$ time in the worst case.
\end{informaltheorem}

The key to our construction lies in employing the same set of
checks for both two-deletion correction and single-deletion
single-substitution correction. Specifically, we
replace the VT syndromes of the differential sequence in
\cite[Theorem~5]{sunge} by two residues corresponding to the
number of occurrences of $001$ and the sum of their ending
positions, thereby saving $2\log n+O(1)$ bits in the global checks.
Furthermore, one redundant bit suffices to impose the local
balance conditions on the transmitted prefix in linear time.
For each choice of the first edit, the residues of the weight
and the first-order VT syndrome determine at most one candidate
for the prefix. Consequently, after linear-time preprocessing,
\revadd{the decoder computes and checks the residues of each of the
$O(n)$ candidates in constant time.}
Table~\ref{tab:comparison} summarizes the above results.

\begin{table}[t]
\caption{Redundancy and running times for binary two-edit correction}
\label{tab:comparison}
\centering
\renewcommand{\arraystretch}{1.15}
\setlength{\tabcolsep}{3pt}
\begin{tabular*}{\linewidth}{@{\extracolsep{\fill}}lccc@{}}
\hline
Result & Redundancy bound in bits & Encoding & Unique decoding\\
\hline
Sun and Ge \cite[Theorem 5]{sunge} & $6\log n+O(\log\log n)$ & --- & ---\\
\revadd{En Gad}~\cite{engad} (existence) & $3\log n+O(\log\log n)$ & --- & ---\\
Gabrys\revadd{, Singhvi, and Yaakobi}~\cite[Theorem 1]{GabrysSinghviYaakobi2026} & $4\log n+O(1)$ & Polynomial & Polynomial\\
Xie and Chen \cite[Theorem 1]{XieChen2026} & $4\log n+O(\log\log n)$ & $\widetilde O(n^{14})$ & $\widetilde O(n^{16})$\\
Bui\revadd{, Wang, Hagiwara, and Vu}~\cite[Theorem 4.3(a)]{BuiEtAl2026} & $4\log n+4\log\log n+O(\log\log\log n)$ & $O(n^6\log^2 n)$ & $O(n^6\log^2 n)$\\
\hline
This paper, fixed residues & $4\log n+12\log\log n+O(1)$ & --- & ---\\
This paper, encoder & $4\log n+13\log\log n+O(1)$ & $O(n)$ & $O(n)$\\
\hline
\end{tabular*}
\par\smallskip
\begin{minipage}{\linewidth}
\footnotesize
The running times are for encoding an arbitrary message and recovering
it in full. A dash indicates that the corresponding result gives
no time bound for the task. We adopt the computational model of each
paper. The construction in \cite{BuiEtAl2026} also corrects adjacent
transpositions. The running times in \cite{XieChen2026,BuiEtAl2026} are measured in bit operations.
Our encoder and decoder each use $O(n)$ word operations and can be
implemented in $O(n\log n)$ bit operations, including preprocessing
(see Remark~\ref{rem:bitcost}).
The notation $\widetilde O$ suppresses polylogarithmic factors.
\end{minipage}
\end{table}

The rest of this paper is organized as follows.
Section~\ref{sec:pre} introduces the notation and the local balance
conditions used throughout this paper. In Section~\ref{sec:common},
we define the block residues and derive several bounds on sums of
positions. Section~\ref{sec:binary} presents our construction of
binary two-edit correcting codes and establishes the corresponding
redundancy bound. In Section~\ref{sec:construction}, we present
linear-time encoding and decoding algorithms for the proposed
codes. Finally, Section~\ref{sec:conclusion} concludes this paper.

}

\section{Preliminaries}\label{sec:pre}
\subsection{Notation}
For integers $i\le j$, let $[i,j]\triangleq\{i,i+1,\ldots,j\}$.
We write $[j]$ for $[1,j]$ and set $[i,j]=\emptyset$ if $i>j$.
Let $\Sigma=\{0,1\}$ denote the binary alphabet and $\Sigma^n$ the set
of all binary sequences of length $n$. We write
$\Sigma^*\triangleq\bigcup_{n\ge0}\Sigma^n$, where
$\Sigma^0=\{\epsilon\}$ and $\epsilon$ denotes the empty sequence.

The complement of a bit $a\in\Sigma$ is $\bar a\triangleq1-a$.
We write $\bm x=x_1\cdots x_n\in\Sigma^n$, where $x_i$
is the $i$th bit of $\bm x$. The bitwise complement of $\bm x$ is
$\overline{\bm x}\triangleq\overline{x_1}\cdots\overline{x_n}$,
where $\overline{x_i}=1-x_i$ for $i\in[n]$.
We use $|\bm x|$ for the length of $\bm x$ and $|A|$ for the
cardinality of a set $A$. For $\bm x\in\Sigma^n$ and
$\bm y\in\Sigma^m$, we define their concatenation as
$\bm x\bm y\triangleq x_1\cdots x_ny_1\cdots y_m$.
For $a\in\Sigma$ and an integer $r\ge0$, let $a^r$ denote
$r$ consecutive copies of $a$, with $a^0=\epsilon$.

For a nonempty set $I=\{i_1,\ldots,i_m\}\subseteq[n]$ with
$i_1<\cdots<i_m$, we call $\bm x_I\triangleq x_{i_1}\cdots x_{i_m}$
a subsequence of $\bm x$. For $I=\emptyset$, set $\bm x_I=\epsilon$.
When $I=[a,b]$ with $1\le a\le b\le n$, we call
$\bm x_I=x_a\cdots x_b$ a substring of $\bm x$.

The Hamming distance between two sequences $\bm x,\bm y\in\Sigma^n$ is
$d_{\mathrm H}(\bm x,\bm y)\triangleq|\{i\in[n]:x_i\ne y_i\}|$.
When $\bm x\ne\bm y$, let
$\lambda(\bm x,\bm y)\triangleq\max\{i:x_i\ne y_i\}-\min\{i:x_i\ne y_i\}+1$
denote the length of the shortest interval containing all positions at
which the two sequences differ. By convention, $\lambda(\bm x,\bm x)=0$.

\subsection{Errors and Codes}
Let $\bm x=x_1\cdots x_n\in\Sigma^n$. A \emph{deletion} removes a bit
$x_i$, an \emph{insertion} adds a bit at any position, and a
\emph{substitution} replaces $x_i$ with $\overline{x_i}$.
Each such operation is called an \emph{edit}.
For $\bm x,\bm y\in\Sigma^*$, the edit distance $d_E(\bm x,\bm y)$
is the minimum number of edits required to transform $\bm x$ into $\bm y$.
For an integer $t\ge0$, the \emph{$t$-edit ball} centered at $\bm x$ is
$\mathcal B_t(\bm x)\triangleq\{\bm z\in\Sigma^*:d_E(\bm x,\bm z)\le t\}$.

For $n\ge2$, the \emph{two-deletion ball} and the
\emph{two-substitution ball} centered at $\bm x\in\Sigma^n$ are
$\mathcal D_2(\bm x)\triangleq\{\bm x_{[n]\setminus\{i,j\}}:1\le i<j\le n\}$
and $\mathcal S_2(\bm x)\triangleq\{\bm z\in\Sigma^n:d_{\mathrm H}(\bm x,\bm z)\le2\}$,
respectively. For distinct $d_x,e_x\in[n]$, let $\bm x(d_x,e_x)$
denote the sequence obtained from $\bm x$ by deleting $x_{d_x}$
and replacing $x_{e_x}$ with $\overline{x_{e_x}}$. Both indices refer
to the original sequence $\bm x$. Thus, in $\bm x(d_x,e_x)$, the substituted
bit occupies position $e_x$ if $e_x<d_x$ and $e_x-1$ if $e_x>d_x$.
For a deletion alone, we write $\bm x(d_x,0)=\bm x_{[n]\setminus\{d_x\}}$.
The \emph{single-deletion single-substitution ball} centered at $\bm x$ is
$\mathcal B_{\rm DS}(\bm x)\triangleq
\{\bm x(d_x,e_x):d_x\in[n],\,e_x\in[0,n]\setminus\{d_x\}\}$.

\begin{definition}
A binary code $\mathcal C\subseteq\Sigma^n$ is called a \emph{two-deletion correcting code}
if $\mathcal D_2(\bm x)\cap\mathcal D_2(\bm y)=\emptyset$ for any two distinct
$\bm x,\bm y\in\mathcal C$.
\end{definition}

\begin{definition}
A binary code $\mathcal C\subseteq\Sigma^n$ is called a \emph{two-substitution correcting code}
if $\mathcal S_2(\bm x)\cap\mathcal S_2(\bm y)=\emptyset$ for any two distinct
$\bm x,\bm y\in\mathcal C$.
\end{definition}

\begin{definition}
A binary code $\mathcal C\subseteq\Sigma^n$ is called a \emph{single-deletion single-substitution
correcting code} if $\mathcal B_{\rm DS}(\bm x)\cap\mathcal B_{\rm DS}(\bm y)=\emptyset$
for any two distinct $\bm x,\bm y\in\mathcal C$.
\end{definition}

\begin{definition}
A binary code $\mathcal C\subseteq\Sigma^n$ is called a \emph{two-edit correcting code}
if $\mathcal B_2(\bm x)\cap\mathcal B_2(\bm y)=\emptyset$ for any two distinct
$\bm x,\bm y\in\mathcal C$.
\end{definition}

The \emph{redundancy} of a nonempty binary code $\mathcal C\subseteq\Sigma^n$
is $\rho(\mathcal C)\triangleq n-\log|\mathcal C|$ bits. Unless otherwise specified, all logarithms are to base $2$.
The following lemma reduces two-edit correction to three cases.

\begin{lemma}[{\cite[Theorem 1]{sunge}}]\label{lem:edits}
For any integer $n\ge2$, a binary code $\mathcal C\subseteq\Sigma^n$ corrects
at most two edits if and only if, for any two distinct codewords
$\bm x,\bm y\in\mathcal C$, we have
$\mathcal D_2(\bm x)\cap\mathcal D_2(\bm y)=\emptyset$,
$\mathcal B_{\rm DS}(\bm x)\cap\mathcal B_{\rm DS}(\bm y)=\emptyset$,
and $\mathcal S_2(\bm x)\cap\mathcal S_2(\bm y)=\emptyset$.
\end{lemma}

It follows from \cite[Sec.~2]{XieChen2026} that
$\mathcal B_2(\bm x)\cap\mathcal B_2(\bm y)\ne\emptyset$ if and only if
$d_E(\bm x,\bm y)\le4$. Thus, for $n\ge2$ and distinct $\bm x,\bm y\in\Sigma^n$
with $d_E(\bm x,\bm y)\le4$, Lemma \ref{lem:edits} applied to
$\{\bm x,\bm y\}$ shows that at least one of the three intersections
in the lemma is nonempty.

\subsection{Useful Tools and Relevant Results}\label{subsec:tools}
\subsubsection{Indicator Functions}
Let $\ind{\cdot}$ denote the indicator function.
For $\bm x=x_1\cdots x_n\in\Sigma^n$ and $a\in\Sigma$, we write
$N_a(\bm x)\triangleq\sum_{i=1}^n\ind{x_i=a}$ for the number of
occurrences of $a$ in $\bm x$. In particular,
$N_1(\bm x)=\sum_{i=1}^n x_i$ and
$N_0(\bm x)=\sum_{i=1}^n\overline{x_i}=n-N_1(\bm x)$.
To record where occurrences of $001$ end, define
$\bm g(\bm x)\in\Sigma^n$ by $\bm g(\bm x)_i=0$ for $i\le2$ and
$\bm g(\bm x)_i\triangleq\ind{x_{i-2}x_{i-1}x_i=001}$ for $3\le i\le n$.
For example, $\bm g(10011001)=00010001$. As no two occurrences of $001$
overlap, $\sum_{i\in I}\bm g(\bm x)_i\le\lceil |I|/3\rceil$
for every interval $I\subseteq[n]$.

\subsubsection{Differential Sequences}
For $\bm x\in\Sigma^n$, set $x_0=x_{n+1}=0$. The differential sequence
$\psi(\bm x)\in\Sigma^{n+1}$ is defined by
$\psi(\bm x)_i\triangleq x_{i-1}\oplus x_i=\ind{x_{i-1}\ne x_i}$
for $i\in[n+1]$, where $\oplus$ denotes addition modulo two.

\begin{observation}[{\cite[Observations 1 and 2]{sunge}}]\label{obs:psichange}
Let $\bm x\in\Sigma^n$. If $\bm y$ is obtained from $\bm x$ by
a single deletion, then $N_1(\psi(\bm y))-N_1(\psi(\bm x))\in\{-2,0\}$.
If $\bm y$ is obtained by a single substitution, then
$N_1(\psi(\bm y))-N_1(\psi(\bm x))\in\{-2,0,2\}$.
\end{observation}

\subsubsection{Higher-Order VT Syndromes}
For $\bm x\in\Sigma^n$, define $\operatorname{VT}^{(0)}(\bm x)\triangleq N_1(\bm x)$.
For each integer $k\ge1$, the $k$th-order VT syndrome of $\bm x$ is
$\operatorname{VT}^{(k)}(\bm x)\triangleq\sum_{i=1}^n(\sum_{j=1}^i j^{k-1})x_i$.
In particular, $\operatorname{VT}^{(1)}(\bm x)=\sum_{i=1}^n i x_i$ and
$2\operatorname{VT}^{(2)}(\bm x)=\sum_{i=1}^n i^2x_i+\operatorname{VT}^{(1)}(\bm x)$.

The following lemma gives a binary two-substitution correcting code based on VT syndromes.

\begin{lemma}[{\cite[Theorem 3]{sunge}}]\label{lem:vt2s}
Let $\bm x,\bm y\in\Sigma^n$ be distinct. If
$\operatorname{VT}^{(j)}(\bm x)\equiv\operatorname{VT}^{(j)}(\bm y)
\pmod{4n^j+1}$ for $j=0,1,2$, then
$\mathcal S_2(\bm x)\cap\mathcal S_2(\bm y)=\emptyset$.
\end{lemma}

\subsubsection{Local Balance}\label{subsec:substr}
Let $n$ be a positive integer and set $h\triangleq\lceil\log n\rceil$,
$w\triangleq h+7$, and $\varepsilon\triangleq7/1000$.
We take $N=n$ for a codeword of length $n$ and $N<n$ for a
proper prefix of a codeword. For $w<N\le n$, define
\begin{equation*}
\begin{aligned}
\mathcal A_{2,N}\triangleq\bigl\{\bm x\in\Sigma^N:\,
\bigl|N_1(\bm x_{[i,i+l-1]})-l/2\bigr|\le4(\varepsilon l+h),
\bigl|N_1(\bm g(\bm x)_{[i,i+l-1]})-l/8\bigr|\le3(\varepsilon l+h)+3/4 &\\
\text{for all }l\in[N-w],\ i\in[N-w-l+1]&\,\bigr\}.
\end{aligned}
\end{equation*}
The last $w$ bits are unrestricted. In the encoding and decoding
algorithms, we use these bits to record the final state of the
prefix encoder.

To facilitate encoding, we seek a sufficient condition for
$\bm x\in\mathcal A_{2,N}$ that can be checked one bit at a time.
At position $i$, we consider both signs of each deviation over
all substrings ending at $i$.

To keep track of trailing zeros in $\bm x=x_1\cdots x_N\in\Sigma^N$, set $\eta_0\triangleq0$.
For $i\in[N-w]$, let $\eta_i\triangleq0$ if $x_i=1$ and
$\eta_i\triangleq\min\{\eta_{i-1}+1,2\}$ if $x_i=0$.
Thus, for $2\le i\le N-w$, we have $\eta_i=2$ if and only if
$x_{i-1}x_i=00$. It follows that $\bm g(\bm x)_i=\ind{\eta_{i-1}=2,\,x_i=1}$
for every $i\in[N-w]$.
Set $\gamma(0)=0$, $\gamma(1)=1/4$, and $\gamma(2)=3/4$.
For a positive integer $\kappa$ and $i\in[N-w]$, define
\begin{equation}\label{eq:increments}
a_1(i)=-a_2(i)\triangleq\frac{\kappa}{4}(x_i-1/2),\quad
a_3(i)=-a_4(i)\triangleq\frac{\kappa}{3}
\bigl(\bm g(\bm x)_i-1/8+\gamma(\eta_i)-\gamma(\eta_{i-1})\bigr).
\end{equation}
For a fixed prefix $\bm x_{[1,i-1]}$, the two choices of $x_i$
give opposite values of $a_1(i)$. We choose $\gamma$ so that
the same holds for $a_3(i)$. For $0\le u<i$, the correction
terms over $[u+1,i]$ telescope to $\gamma(\eta_i)-\gamma(\eta_u)$.

For each $j\in[4]$, we seek to ensure
$\sum_{k=u+1}^i a_j(k)<\kappa(\varepsilon(i-u)+h)$ for all $0\le u<i$.
Subtracting $\kappa\varepsilon$ from each summand makes the bound independent
of $u$, so it suffices to compare the maximum with $\kappa h$.
Let $p_j(0)\triangleq0$. For $i\in[N-w]$, define
\begin{equation}\label{eq:state}
p_j(i)\triangleq\max_{0\le u\le i}\sum_{k=u+1}^i
\bigl(a_j(k)-\kappa\varepsilon\bigr)
=\max\{0,p_j(i-1)+a_j(i)-\kappa\varepsilon\}.
\end{equation}
Indeed, $u=i$ contributes zero, and the maximum over $0\le u<i$ is
$p_j(i-1)+a_j(i)-\kappa\varepsilon$.

Set $\delta\triangleq\kappa h$. For $0\le i<N-w$ and $j\in[4]$,
denote by $p'_j(b)$ the value of $p_j(i+1)$ when
$b\in\Sigma$ is appended to $\bm x_{[1,i]}$.
The following lemma uses these maxima to give a sufficient
condition for $\bm x\in\mathcal A_{2,N}$ and a lower bound on
$|\mathcal A_{2,N}|$.

\begin{lemma}\label{lem:admsize}
Let $n,N$ be positive integers with $h=\lceil\log n\rceil\ge14$
and $w=h+7<N\le n$. With $\kappa,\delta$ as above, let
$\xi>1$ satisfy $2^{5/4}\le\xi^\kappa\le e^{128\varepsilon}$.
\begin{enumerate}
\renewcommand{\labelenumi}{(\roman{enumi})}
\item If $\bm x\in\Sigma^N$ satisfies $p_j(i)<\delta$ for every
$i\in[N-w]$ and $j\in[4]$, then $\bm x\in\mathcal A_{2,N}$.
\item For every prefix of length $0\le i<N-w$ and every $j\in[4]$,
$\tfrac12\bigl(\xi^{p'_j(0)}+\xi^{p'_j(1)}\bigr)\le1+\xi^{p_j(i)}$.
\item $|\mathcal A_{2,N}|\ge2^{N-1}$.
\end{enumerate}
\end{lemma}
\begin{IEEEproof}
For (i), fix an interval $I=[i,i+l-1]\subseteq[N-w]$.
By \eqref{eq:state}, $p_j(i+l-1)=\max_{0\le u\le i+l-1}
\sum_{k=u+1}^{i+l-1}(a_j(k)-\kappa\varepsilon)$.
Taking $u=i-1$ and noting that $|I|=l$, we obtain
$\sum_{k\in I}a_j(k)-\kappa\varepsilon l
\le p_j(i+l-1)<\delta=\kappa h$ for every $j\in[4]$.
By \eqref{eq:increments}, $a_2(k)=-a_1(k)$ and $a_4(k)=-a_3(k)$
for every $k\in I$. Hence, for $j=1,3$,
$\bigl|\sum_{k\in I}a_j(k)\bigr|
=\max\{\sum_{k\in I}a_j(k),\sum_{k\in I}a_{j+1}(k)\}
<\kappa(\varepsilon l+h)$.
The first condition follows from $\bigl|N_1(\bm x_I)-l/2\bigr|
=\bigl|\sum_{k\in I}(x_k-1/2)\bigr|
=\tfrac{4}{\kappa}\bigl|\sum_{k\in I}a_1(k)\bigr|
\le4(\varepsilon l+h)$.
For the second, note that $\sum_{k\in I}(\gamma(\eta_k)-\gamma(\eta_{k-1}))
=\gamma(\eta_{i+l-1})-\gamma(\eta_{i-1})$ and
$0\le\gamma(r)\le3/4$ for $r=0,1,2$. It follows that
\begin{equation*}
\left|N_1(\bm g(\bm x)_I)-\frac l8\right|
=\left|\frac3\kappa\sum_{k\in I}a_3(k)
-\gamma(\eta_{i+l-1})+\gamma(\eta_{i-1})\right|
\le3(\varepsilon l+h)+\frac34 .
\end{equation*}
Thus, $\bm x\in\mathcal A_{2,N}$.

For (ii), fix the prefix $\bm x_{[1,i]}$ and $j\in[4]$, and choose $x_{i+1}$
uniformly from $\Sigma$. By \eqref{eq:state},
$\xi^{p_j(i+1)}\le1+\xi^{p_j(i)}\xi^{a_j(i+1)-\kappa\varepsilon}$.
It therefore suffices to show that $\mathbb E[\xi^{a_j(i+1)-\kappa\varepsilon}]\le1$.

By \eqref{eq:increments}, changing $x_{i+1}$ from $0$ to $1$
reverses the signs of $a_1(i+1)$ and $a_2(i+1)$.
For $\eta_i=0,1,2$, respectively, the quantity
$\bm g(\bm x)_{i+1}-1/8+\gamma(\eta_{i+1})-\gamma(\eta_i)$
takes the values $1/8,3/8,-1/8$ when $x_{i+1}=0$ and
$-1/8,-3/8,1/8$ when $x_{i+1}=1$.
Thus, the two choices yield opposite values of $a_j(i+1)$, with
$|a_j(i+1)|\le\max\{(\kappa/4)(1/2),(\kappa/3)(3/8)\}=\kappa/8$.
Writing these values as $a$ and $-a$, we have
$\mathbb E[\xi^{a_j(i+1)}]=(\xi^a+\xi^{-a})/2=\cosh(a\ln\xi)$.
The Taylor expansion of $\cosh t$ together with $(2k)!\ge2^kk!$ gives
$\cosh t\le e^{t^2/2}$. Hence,
\begin{equation*}
\mathbb E\bigl[\xi^{a_j(i+1)-\kappa\varepsilon}\bigr]
\le\xi^{-\kappa\varepsilon}\cosh\left(\frac{\kappa\ln\xi}{8}\right)
\le\exp\left(\kappa\ln\xi\left(\frac{\kappa\ln\xi}{128}-\varepsilon\right)\right)
\le1 ,
\end{equation*}
where we used $\kappa\ln\xi\le128\varepsilon$. Consequently,
$\tfrac12(\xi^{p'_j(0)}+\xi^{p'_j(1)})
=\mathbb E[\xi^{p_j(i+1)}]
\le1+\xi^{p_j(i)}\mathbb E[\xi^{a_j(i+1)-\kappa\varepsilon}]
\le1+\xi^{p_j(i)}$.

For (iii), choose $\bm x$ uniformly from $\Sigma^N$. By (i), it
suffices to bound $\Pr(\max_{j\in[4],\,i\in[N-w]}p_j(i)\ge\delta)$.
For each $j\in[4]$, define the stopping time
$T_j=\min\bigl(\{i\in[N-w]:p_j(i)\ge\delta\}\cup\{N-w+1\}\bigr)$.
Fix $0\le i<N-w$. If $T_j\le i$, then
$\mathbb E[\xi^{p_j(\min\{i+1,T_j\})}\mid\bm x_{[1,i]}]
=\xi^{p_j(T_j)}$.
If $T_j>i$, then (ii) gives
$\mathbb E[\xi^{p_j(\min\{i+1,T_j\})}\mid\bm x_{[1,i]}]
=\tfrac12(\xi^{p'_j(0)}+\xi^{p'_j(1)})
\le1+\xi^{p_j(i)}$.
In either case,
$\mathbb E[\xi^{p_j(\min\{i+1,T_j\})}\mid\bm x_{[1,i]}]
\le1+\xi^{p_j(\min\{i,T_j\})}$.
Taking expectations and summing over $i=0,\ldots,N-w-1$ yields
$\mathbb E[\xi^{p_j(\min\{N-w,T_j\})}]\le\xi^{p_j(0)}+N-w=N-w+1$.
On the event $T_j\le N-w$, $p_j(\min\{N-w,T_j\})=p_j(T_j)\ge\delta$.
Hence, $\xi^\delta\Pr(T_j\le N-w)\le
\mathbb E[\xi^{p_j(\min\{N-w,T_j\})}]\le N-w+1$.
By (i) and the union bound,
\begin{equation*}
\frac{|\mathcal A_{2,N}|}{2^N}
\ge1-\sum_{j=1}^4\Pr(T_j\le N-w)
\ge1-4(N-w+1)\xi^{-\delta}
\ge1-4\cdot2^{-h/4}>\frac12 ,
\end{equation*}
where we used $N-w+1\le2^h$, $\xi^\delta\ge2^{5h/4}$, and $h\ge14$.
\end{IEEEproof}

\subsubsection{Two-Edit Correction on Short Substrings}
We use the following property of the edit distance on substrings.

\begin{lemma}[{\cite[Lemma 3]{XieChen2026}}]\label{lem:restrict}
Let $n\ge0$ and $\bm x,\bm y\in\Sigma^n$. For any interval
$I\subseteq[n]$, we have $d_E(\bm x_I,\bm y_I)\le d_E(\bm x,\bm y)$.
\end{lemma}

For $\bm x\in\Sigma^n$ and $i\in[n+2]$, define
$r_i(\bm x)\triangleq\sum_{j=1}^{i-1}\psi(\bm x)_j$.
In particular, $r_1(\bm x)=0$ and
$r_{n+2}(\bm x)=N_1(\psi(\bm x))$. We use the following result
for sequences at edit distance at most four.

\begin{lemma}[{\cite[Theorem 4]{PiZhang2025}}]\label{lem:pz}
Let $n\ge7$ and let $\bm x,\bm y\in\Sigma^n$ satisfy $d_E(\bm x,\bm y)\le4$.
If $r_{n+2}(\bm x)\equiv r_{n+2}(\bm y)\pmod9$ and
$\sum_{i=1}^{n+2}i^j r_i(\bm x)\equiv\sum_{i=1}^{n+2}i^j r_i(\bm y)
\pmod{M_j}$ for $j=0,1,2$, where
$(M_0,M_1,M_2)=(4n,2n^2,2n^3)$, then $\bm x=\bm y$.
\end{lemma}

For $n\ge7$, $\bm x\in\Sigma^n$, and $j=0,1,2$, let $M_j$ be as in
Lemma \ref{lem:pz} and define
$\varphi_j(\bm x)\triangleq(\sum_{i=1}^{n+2}i^jr_i(\bm x))\bmod M_j$.
To reduce the number of bits, we take $r_{n+2}(\bm x)$ modulo $5$ and set
\begin{equation}\label{eq:phi}
\varphi(\bm x)\triangleq
\bigl(\bigl((r_{n+2}(\bm x)\bmod5)M_0+\varphi_0(\bm x)\bigr)M_1+\varphi_1(\bm x)\bigr)M_2+\varphi_2(\bm x).
\end{equation}
Dividing $\varphi(\bm x)$ and the successive quotients by $M_2$, $M_1$, and $M_0$
yields the remainders $\varphi_2(\bm x)$, $\varphi_1(\bm x)$, and
$\varphi_0(\bm x)$, respectively. The final quotient is
$r_{n+2}(\bm x)\bmod5$.

\begin{corollary}\label{cor:fingerprint}
For $n\ge7$ and $\bm x\in\Sigma^n$, we have
$0\le\varphi(\bm x)<5M_0M_1M_2=80n^6$.
If $\bm x,\bm y\in\Sigma^n$ satisfy $d_E(\bm x,\bm y)\le4$ and
$\varphi(\bm x)=\varphi(\bm y)$, then $\bm x=\bm y$.
\end{corollary}
\begin{IEEEproof}
Since $r_{n+2}(\bm x)\bmod5\in[0,4]$ and
$\varphi_j(\bm x)\in[0,M_j-1]$ for $j=0,1,2$, it follows from \eqref{eq:phi}
that $0\le\varphi(\bm x)
\le((4M_0+M_0-1)M_1+M_1-1)M_2+M_2-1
=5M_0M_1M_2-1=80n^6-1$. If
$\varphi(\bm x)=\varphi(\bm y)$, comparison of the residues gives
$r_{n+2}(\bm x)\equiv r_{n+2}(\bm y)\pmod5$ and
$\varphi_j(\bm x)=\varphi_j(\bm y)$ for $j=0,1,2$.
Recall that $\psi(\bm x)_i=x_{i-1}\oplus x_i$ and $x_0=x_{n+1}=0$.
Thus, $r_{n+2}(\bm x)=\sum_{i=1}^{n+1}\psi(\bm x)_i
\equiv\sum_{i=1}^{n+1}(x_{i-1}+x_i)
=2N_1(\bm x)\equiv0\pmod2$.
Similarly, $r_{n+2}(\bm y)\equiv0\pmod2$.
Together with $r_{n+2}(\bm x)\equiv r_{n+2}(\bm y)\pmod5$,
this gives $r_{n+2}(\bm x)\equiv r_{n+2}(\bm y)\pmod{10}$.
Moreover, Observation \ref{obs:psichange} implies that
$|r_{n+2}(\bm x)-r_{n+2}(\bm y)|
\le2d_E(\bm x,\bm y)\le8<10$,
since an insertion is the inverse of a deletion.
Hence, $|r_{n+2}(\bm x)-r_{n+2}(\bm y)|=0$.
Lemma \ref{lem:pz} now gives $\bm x=\bm y$.
\end{IEEEproof}

\section{Block Residues and Position Sums}\label{sec:common}
For $\bm x,\bm y\in\Sigma^N$ with $d_E(\bm x,\bm y)\le4$ and
$\lambda(\bm x,\bm y)\le D$, we show that two block residues suffice
to determine whether $\bm x=\bm y$.
Let $D,N$ be integers with $D\ge7$ and $2D<N$. Set
$t\triangleq\lfloor N/D\rfloor$ and partition $[N]$ into the intervals
$I_j\triangleq[(j-1)D+1,jD]$ for $1\le j<t$ and
$I_t\triangleq[(t-1)D+1,N]$. For $\bm x\in\Sigma^N$, write
$\bm x=\bm x^{(D,1)}\cdots\bm x^{(D,t)}$, where
$\bm x^{(D,j)}\triangleq\bm x_{I_j}$ for $j\in[t]$.
Since $|I_t|=D+(N-tD)$ and $0\le N-tD<D$, we have
$D\le |I_j|<2D$ for every $j\in[t]$. By Corollary \ref{cor:fingerprint},
$0\le\varphi(\bm x^{(D,j)})<80|I_j|^6<80(2D)^6$.

For integers $r\ge1$ and $a\in[0,2^r-1]$, let $\operatorname{rep}_r(a)$
denote the $r$-bit binary representation of $a$, padded with leading zeros.
Set $b\triangleq\lceil\log(80(2D)^6)\rceil$. For $e=0,1$, define
\begin{equation}\label{eq:pieces}
F_e(\bm x)\triangleq
\bigoplus_{\substack{j\in[t]\\j\equiv e\pmod2}}
\operatorname{rep}_b\bigl(\varphi(\bm x^{(D,j)})\bigr)
\in\Sigma^b ,
\end{equation}
where $\oplus$ denotes bitwise addition modulo two.

\begin{lemma}\label{lem:pieces}
Let $D\ge7$, $2D<N$, and $\bm x,\bm y\in\Sigma^N$ with
$d_E(\bm x,\bm y)\le4$ and $\lambda(\bm x,\bm y)\le D$.
If $F_e(\bm x)=F_e(\bm y)$ for $e=0,1$, then $\bm x=\bm y$.
\end{lemma}
\begin{IEEEproof}
Suppose that $\bm x\ne\bm y$. Let $i=\min\{k\in[N]:x_k\ne y_k\}$
and take $j\in[t]$ with $i\in I_j$. Then
$\{k\in[N]:x_k\ne y_k\}\subseteq[i,i+\lambda(\bm x,\bm y)-1]$.
If $j<t$, then $i+\lambda(\bm x,\bm y)-1\le jD+D-1\le\max I_{j+1}$,
so all differing positions lie in $I_j\cup I_{j+1}$.
If $j=t$, they lie in $I_t$.
In either case, $\bm x^{(D,k)}=\bm y^{(D,k)}$ for every
$k\in[t]\setminus\{j\}$ with $k\equiv j\pmod2$.
Taking $e=j\bmod2$ in \eqref{eq:pieces} and canceling equal terms, we obtain
\begin{equation*}
0^b=F_e(\bm x)\oplus F_e(\bm y)
=\operatorname{rep}_b\bigl(\varphi(\bm x^{(D,j)})\bigr)
\oplus\operatorname{rep}_b\bigl(\varphi(\bm y^{(D,j)})\bigr).
\end{equation*}
Hence $\varphi(\bm x^{(D,j)})=\varphi(\bm y^{(D,j)})$.
By Lemma \ref{lem:restrict},
$d_E(\bm x^{(D,j)},\bm y^{(D,j)})
\le d_E(\bm x,\bm y)\le4$. By Corollary \ref{cor:fingerprint},
$\bm x^{(D,j)}=\bm y^{(D,j)}$, contradicting $x_i\ne y_i$.
\end{IEEEproof}

By Lemma \ref{lem:pieces}, for $\bm x,\bm y\in\Sigma^N$ with
$d_E(\bm x,\bm y)\le4$ and $F_e(\bm x)=F_e(\bm y)$ for $e=0,1$,
it suffices to show that $\lambda(\bm x,\bm y)\le D$ to conclude
that $\bm x=\bm y$. To this end, we consider
$\operatorname{VT}^{(1)}(\bm x)$, $\sum_{i=1}^N i^2x_i$, and
$\operatorname{VT}^{(1)}(\bm g(\bm x))$.
The following lemma bounds the change in $\sum_{i=1}^n i^jx_i$
for $j=0,1,2$ under a single deletion or substitution.

\begin{lemma}\label{lem:editmom}
Let $\bm x\in\Sigma^n$ and $d\in[n]$. If $\bm z=\bm x(d,0)$ or
$\bm z=\bm x_{[1,d-1]}\overline{x_d}\bm x_{[d+1,n]}$, then
$|N_1(\bm x)-N_1(\bm z)|\le1$ and
$\bigl|\sum_{i=1}^n i^jx_i-\sum_{i=1}^{|\bm z|}i^jz_i\bigr|\le n^j$
for $j=1,2$.
\end{lemma}
\begin{IEEEproof}
If $\bm z=\bm x(d,0)$, then $z_i=x_i$ for $i<d$ and $z_i=x_{i+1}$
for $d\le i\le n-1$. Hence, for $j=0,1,2$,
\begin{equation*}
0\le\sum_{i=1}^n i^jx_i-\sum_{i=1}^{n-1}i^jz_i
=d^jx_d+\sum_{i=d+1}^n\bigl(i^j-(i-1)^j\bigr)x_i
\le d^j+\sum_{i=d+1}^n\bigl(i^j-(i-1)^j\bigr)=n^j .
\end{equation*}
For a substitution at position $d$, $\bigl|\sum_{i=1}^n i^j(x_i-z_i)\bigr|
=d^j|x_d-\overline{x_d}|=d^j\le n^j$.
\end{IEEEproof}

To see how a deletion or a substitution affects $\operatorname{VT}^{(1)}(\bm g(\bm x))$,
consider an occurrence of $001$ ending at $i>d+2$. Deleting $x_d$
shifts its ending position to $i-1$, whereas replacing $x_d$ with
$\overline{x_d}$ leaves it at $i$.

\begin{lemma}\label{lem:pattern}
Let $\bm z$ be obtained from $\bm x\in\Sigma^n$ by a deletion or
a substitution at position $d\in[n]$. Set
$\alpha=N_1(\bm g(\bm x))-N_1(\bm g(\bm z))$.
Then $\alpha\in\{-1,0,1\}$, with $\alpha\ge0$ if $x_d=0$ is deleted.
Moreover, for some $E$ with $|E|\le2$,
\begin{equation}\label{eq:single}
\operatorname{VT}^{(1)}(\bm g(\bm x))-\operatorname{VT}^{(1)}(\bm g(\bm z))=
\begin{cases}
\displaystyle\sum_{i=d}^{n-1}\bm g(\bm z)_i+d\alpha+E,
&\text{for a deletion},\\
d\alpha+E,&\text{for a substitution}.
\end{cases}
\end{equation}
\end{lemma}
\begin{IEEEproof}
Put $t=n-|\bm z|\in\{0,1\}$, $I=[d,d+2]\cap[n]$, and
$J=[d,d+2-t]\cap[n-t]$. By the definition of $\bm g$,
$\bm g(\bm x)_i=\bm g(\bm z)_i$ for $i<d$ and
$\bm g(\bm x)_i=\bm g(\bm z)_{i-t}$ for $i>d+2$. Thus,
$\alpha=N_1(\bm g(\bm x)_I)-N_1(\bm g(\bm z)_J)$.
Since $|I|,|J|\le3$ and occurrences cannot overlap, we have
$N_1(\bm g(\bm x)_I),N_1(\bm g(\bm z)_J)\in\{0,1\}$ and hence
$\alpha\in\{-1,0,1\}$. Accounting for the shift gives
\begin{align*}
\operatorname{VT}^{(1)}(\bm g(\bm x))-\operatorname{VT}^{(1)}(\bm g(\bm z))
-t\sum_{i=d}^{n-t}\bm g(\bm z)_i
&=\sum_{i\in I}i\,\bm g(\bm x)_i-\sum_{i\in J}(i+t)\bm g(\bm z)_i\\
&=d\alpha+\sum_{i\in I}(i-d)\bm g(\bm x)_i
-\sum_{i\in J}(i+t-d)\bm g(\bm z)_i.
\end{align*}
Let $E\triangleq\sum_{i\in I}(i-d)\bm g(\bm x)_i
-\sum_{i\in J}(i+t-d)\bm g(\bm z)_i$.
Since $0\le i-d\le2$ for $i\in I$ and $0\le i+t-d\le2$
for $i\in J$, each sum lies in $[0,2]$. Hence, $|E|\le2$.
Substituting $t=1$ for a deletion and $t=0$ for a substitution
yields \eqref{eq:single}.
Finally, suppose that $\bm z=\bm x(d,0)$ and $x_d=0$. For any $i\in J$
with $\bm g(\bm z)_i=1$, we have $i\in\{d,d+1\}$,
$\bm x_{[i-2,i+1]}=0001$, and $\bm g(\bm x)_{i+1}=1$.
Thus $N_1(\bm g(\bm z)_J)\le N_1(\bm g(\bm x)_I)$ and $\alpha\ge0$.
\end{IEEEproof}

The following lemma estimates $\sum_{i\in I}w_i a_i$ using bounds
on $\sum_{i\in J}a_i$ over all subintervals $J$ of $I$.

\begin{lemma}\label{lem:affine}
Let $I$ be a finite nonempty interval of integers and let $a_i,w_i\in\mathbb R$
for $i\in I$. Suppose that $|\sum_{i\in J}a_i|\le\alpha|J|+\beta$
for every subinterval $J$ of $I$, where $\alpha,\beta\ge0$.
If the weights $w_i$ are monotone, then, with $t_+=\max\{t,0\}$,
\begin{equation*}
\left|\sum_{i\in I}w_i a_i\right|
\le\alpha\sum_{i\in I}|w_i|
+\beta\left(\max_{i\in I}(w_i)_++\max_{i\in I}(-w_i)_+\right).
\end{equation*}
\end{lemma}
\begin{IEEEproof}
For $t>0$, put $J_t\triangleq\{i\in I:w_i\ge t\}$ and
$b=\max_{i\in I}(w_i)_+$. By monotonicity, $J_t$ is either empty
or an interval. Since $(w_i)_+=\int_0^b\ind{i\in J_t}\,dt$, we have
\begin{equation*}
\left|\sum_{i\in I}(w_i)_+a_i\right|
=\left|\int_0^b\sum_{i\in J_t}a_i\,dt\right|
\le\int_0^b(\alpha|J_t|+\beta)\,dt
=\alpha\sum_{i\in I}(w_i)_++\beta b .
\end{equation*}
Applying the same bound to $-w_i$ and using
$w_i=(w_i)_+-(-w_i)_+$ and $|w_i|=(w_i)_++(-w_i)_+$, we obtain the result.
\end{IEEEproof}

\section{Binary Two-Edit Correcting Codes}\label{sec:binary}
In this section, we construct a binary two-edit correcting code of
length $n$ with a redundancy of at most $4\log n+12\log\log n+O(1)$ bits.
We impose five global constraints to bound $\lambda(\bm x,\bm y)$.
Specifically, let $\bm x\in\mathcal A_{2,N}$ and $\bm y\in\Sigma^N$
be distinct sequences with the same five residues. We show that
$\lambda(\bm x,\bm y)\le345\lceil\log n\rceil$ whenever
$\mathcal D_2(\bm x)\cap\mathcal D_2(\bm y)\ne\emptyset$ or
$\mathcal B_{\rm DS}(\bm x)\cap\mathcal B_{\rm DS}(\bm y)\ne\emptyset$.
In either case, Lemma \ref{lem:pieces} distinguishes the two
sequences by their block residues. For two substitutions, we use
Lemma \ref{lem:vt2s}.
\subsection{Construction and Main Result}
\begin{construction}\label{con:bchecks}
Let $n,N$ be positive integers. Set $h=\lceil\log n\rceil$,
$w=h+7$, and $D\triangleq345h$. Assume that $D\ge7$ and $2D<N\le n$.
Let $b=\lceil\log(80(2D)^6)\rceil$ and fix
$s_1,s_2\in[0,4]$, $\bm t_0,\bm t_1\in\Sigma^b$,
$\beta_j\in[0,4n^j]$ for $j=1,2$, and $\beta_3\in[0,8n+8]$.
For $\bm s=(s_1,s_2,\bm t_0,\bm t_1,\beta_1,\beta_2,\beta_3)$,
we define $\mathcal C_2(\bm s)$ to be the set of all $\bm x\in\mathcal A_{2,N}$
satisfying the following conditions.
\begin{enumerate}
\renewcommand{\labelenumi}{(\roman{enumi})}
\item $N_1(\bm x)\equiv s_1\pmod5$ and
$N_1(\bm g(\bm x))\equiv s_2\pmod5$.
\item $F_e(\bm x)=\bm t_e$ for $e=0,1$.
\item $\operatorname{VT}^{(1)}(\bm x)\equiv\beta_1\pmod{4n+1}$ and
$\sum_{i=1}^N i^2x_i\equiv\beta_2\pmod{4n^2+1}$.
\item $\operatorname{VT}^{(1)}(\bm g(\bm x))\equiv\beta_3\pmod{8n+9}$.
\end{enumerate}
\end{construction}
As $690h=2D<N\le n\le2^h$ and $2^h\le690h$ for $1\le h\le13$,
Construction \ref{con:bchecks} requires $h\ge14$.
To avoid testing $\bm y\in\mathcal A_{2,N}$ for each $\bm y$
confusable with $\bm x$, we allow arbitrary $\bm y\in\Sigma^N$
in the following two lemmas.

\begin{lemma}\label{lem:binarydd}
With the parameters as in Construction \ref{con:bchecks}, let
$\bm x\in\mathcal A_{2,N}$ and $\bm y\in\Sigma^N$ be distinct
sequences with the same residues in (i), (iii), and (iv).
If $\mathcal D_2(\bm x)\cap\mathcal D_2(\bm y)\ne\emptyset$,
then $\lambda(\bm x,\bm y)\le D$.
\end{lemma}

\begin{lemma}\label{lem:binaryds}
With the parameters as in Construction \ref{con:bchecks}, let
$\bm x\in\mathcal A_{2,N}$ and $\bm y\in\Sigma^N$ be distinct
sequences with the same residues in (i), (iii), and (iv).
If $\mathcal B_{\rm DS}(\bm x)\cap\mathcal B_{\rm DS}(\bm y)\ne\emptyset$,
then $\lambda(\bm x,\bm y)\le D$.
\end{lemma}

We apply these two lemmas to show that $\mathcal C_2(\bm s)$
corrects two edits and to bound its redundancy.

\begin{theorem}\label{the:binary}
Suppose that $\bm x\in\mathcal A_{2,N}$ and $\bm y\in\Sigma^N$
satisfy (i)--(iv) of Construction \ref{con:bchecks}
with the same residues. If $d_E(\bm x,\bm y)\le4$, then
$\bm x=\bm y$. In particular, $\mathcal C_2(\bm s)$ is a binary
two-edit correcting code. Moreover, when $N=n$, there exists
a choice of $\bm s$ such that
$\rho(\mathcal C_2(\bm s))\le1+m=4\log n+12\log\log n+O(1)$,
where $m\triangleq
\lceil\log(25(4n+1)(4n^2+1)(8n+9))\rceil+2b$.
\end{theorem}
\begin{IEEEproof}
Suppose to the contrary that $\bm x\ne\bm y$. Then $d_E(\bm x,\bm y)\le4$ implies
$\mathcal B_2(\bm x)\cap\mathcal B_2(\bm y)\ne\emptyset$.
By Lemma \ref{lem:edits} applied to $\{\bm x,\bm y\}$, at least
one of the following three intersections is nonempty.

If $\mathcal D_2(\bm x)\cap\mathcal D_2(\bm y)\ne\emptyset$ or
$\mathcal B_{\rm DS}(\bm x)\cap\mathcal B_{\rm DS}(\bm y)\ne\emptyset$,
then (i), (iii), and (iv) imply $\lambda(\bm x,\bm y)\le D$
by Lemmas \ref{lem:binarydd} and \ref{lem:binaryds}, respectively.
Moreover, $F_e(\bm x)=F_e(\bm y)$ for $e=0,1$ by (ii).
It follows from Lemma \ref{lem:pieces} that $\bm x=\bm y$, a contradiction.

If $\mathcal S_2(\bm x)\cap\mathcal S_2(\bm y)\ne\emptyset$,
then $d_{\mathrm H}(\bm x,\bm y)\le4$. Thus, for $j=0,1,2$,
we have $\bigl|\sum_{i=1}^N i^j(x_i-y_i)\bigr|
\le\sum_{i:x_i\ne y_i}i^j
\le N^jd_{\mathrm H}(\bm x,\bm y)\le4n^j$.
Together with (i) and (iii), this bound implies that
$\sum_{i=1}^N i^j(x_i-y_i)=0$ for $j=0,1,2$.
As $2\operatorname{VT}^{(2)}(\bm x)=\sum_{i=1}^N(i^2+i)x_i$,
we have $\operatorname{VT}^{(j)}(\bm x)
=\operatorname{VT}^{(j)}(\bm y)$ for $j=0,1,2$.
Lemma \ref{lem:vt2s} now gives
$\mathcal S_2(\bm x)\cap\mathcal S_2(\bm y)=\emptyset$, again a contradiction.

Hence, $\bm x=\bm y$ and $\mathcal C_2(\bm s)$ is a binary
two-edit correcting code.

For $N=n$, Lemma \ref{lem:admsize}(iii) gives
$|\mathcal A_{2,n}|\ge2^{n-1}$. The number of choices of
$\bm s$ in Construction \ref{con:bchecks} is
$5^2\cdot2^{2b}(4n+1)(4n^2+1)(8n+9)\le2^m$.
By the pigeonhole principle, some choice of $\bm s$ satisfies
$|\mathcal C_2(\bm s)|\ge|\mathcal A_{2,n}|/2^m\ge2^{n-1-m}$.
Consequently, $\rho(\mathcal C_2(\bm s))
=n-\log|\mathcal C_2(\bm s)|\le1+m
=4\log n+12\log\log n+O(1)$,
where the last equality follows from
$b=\lceil\log(80(2D)^6)\rceil$ and $D=345\lceil\log n\rceil$.
\end{IEEEproof}

Both Lemmas \ref{lem:binarydd} and \ref{lem:binaryds} rely on the
following equalities derived from (i), (iii), and (iv) of
Construction \ref{con:bchecks}.

\begin{lemma}\label{lem:binlift}
Suppose that $\bm x,\bm y\in\Sigma^N$ have the same residues
in (i), (iii), and (iv) of Construction \ref{con:bchecks} and that either
$\mathcal D_2(\bm x)\cap\mathcal D_2(\bm y)\ne\emptyset$ or
$\mathcal B_{\rm DS}(\bm x)\cap\mathcal B_{\rm DS}(\bm y)\ne\emptyset$.
Then $N_1(\bm g(\bm x))=N_1(\bm g(\bm y))$,
$\operatorname{VT}^{(1)}(\bm g(\bm x))=\operatorname{VT}^{(1)}(\bm g(\bm y))$, and
$\operatorname{VT}^{(j)}(\bm x)=\operatorname{VT}^{(j)}(\bm y)$
for $j=0,1,2$. Moreover, $\sum_{i=1}^N f(i)(x_i-y_i)=0$
for every polynomial $f$ of degree at most two.
\end{lemma}
\begin{IEEEproof}
Choose $\bm z\in\mathcal D_2(\bm x)\cap\mathcal D_2(\bm y)$ or
$\bm z\in\mathcal B_{\rm DS}(\bm x)\cap\mathcal B_{\rm DS}(\bm y)$.
Applying Lemmas \ref{lem:editmom} and \ref{lem:pattern} to the edits
that yield this common output gives the following bounds,
where $j=0,1,2$ in the second inequality.
\begin{align*}
|N_1(\bm g(\bm x))-N_1(\bm g(\bm y))|
&\le |N_1(\bm g(\bm x))-N_1(\bm g(\bm z))|
    +|N_1(\bm g(\bm y))-N_1(\bm g(\bm z))|\le2+2=4,\\
\left|\sum_{i=1}^N i^j(x_i-y_i)\right|
&\le\left|\sum_{i=1}^N i^jx_i-\sum_{i=1}^{|\bm z|}i^jz_i\right|
+\left|\sum_{i=1}^N i^jy_i-\sum_{i=1}^{|\bm z|}i^jz_i\right|
\le4n^j .
\end{align*}
The sum in \eqref{eq:single} contains at most $N$ bits.
Moreover, $|d\alpha|\le N$ and $|E|\le2$. Applying \eqref{eq:single} at most twice yields
$|\operatorname{VT}^{(1)}(\bm g(\bm x))-\operatorname{VT}^{(1)}(\bm g(\bm z))|\le2(2N+2)$.
The same bound holds with $\bm y$ in place of $\bm x$.
By the triangle inequality,
$|\operatorname{VT}^{(1)}(\bm g(\bm x))-\operatorname{VT}^{(1)}(\bm g(\bm y))|
\le4(2N+2)\le8n+8$.
Comparing these bounds with the moduli in (i), (iii), and (iv),
we obtain $N_1(\bm g(\bm x))=N_1(\bm g(\bm y))$ and
$\operatorname{VT}^{(1)}(\bm g(\bm x))=\operatorname{VT}^{(1)}(\bm g(\bm y))$.
Moreover, for $j=0,1,2$, we have $\sum_{i=1}^N i^j(x_i-y_i)=0$.
The cases $j=0,1$ yield the desired equalities for $\operatorname{VT}^{(0)}$
and $\operatorname{VT}^{(1)}$, while
$2(\operatorname{VT}^{(2)}(\bm x)-\operatorname{VT}^{(2)}(\bm y))
=\sum_{i=1}^N(i^2+i)(x_i-y_i)=0$.
For $f(i)=a+bi+ci^2$, it follows that
$\sum_{i=1}^N f(i)(x_i-y_i)
=a\sum_{i=1}^N(x_i-y_i)+b\sum_{i=1}^N i(x_i-y_i)
+c\sum_{i=1}^N i^2(x_i-y_i)=0$.
\end{IEEEproof}

Observe that for distinct $\bm x,\bm y\in\Sigma^N$,
$N_1(\bm x)=N_1(\bm y)$ implies $1\le N_1(\bm x)=N_1(\bm y)\le N-1$.
The following lemma describes the relative positions of the edits.

\begin{lemma}[{\cite[Claims 2, 3, and 9, Lemmas 11, 12, and 18]{sunge}}]\label{lem:bindel}
Let $n\ge2$ be an integer and let $\bm x,\bm y\in\Sigma^n$ be distinct
sequences such that $\operatorname{VT}^{(j)}(\bm x)=\operatorname{VT}^{(j)}(\bm y)$ for $j=0,1,2$.
\begin{enumerate}
\renewcommand{\labelenumi}{(\roman{enumi})}
\item Suppose $\bm z=\bm x_{[n]\setminus\{d_x,d'_x\}}
=\bm y_{[n]\setminus\{d_y,d'_y\}}$, where $d_x<d'_x$ and $d_y<d'_y$
are positions in $[n]$. If $d_x\le d_y$, then $d_x<d'_x\le d_y<d'_y$ and
$\{x_{d_x},x_{d'_x}\}=\{y_{d_y},y_{d'_y}\}=\{0,1\}$.
\item For every $\bm z\in\mathcal B_{\rm DS}(\bm x)\cap\mathcal B_{\rm DS}(\bm y)$,
there exist $d_x,e_x,d_y,e_y\in[n]$ with $d_x\ne e_x$ and $d_y\ne e_y$
such that $x_{d_x}=y_{d_y}$, $x_{e_x}=y_{e_y}$, and
$\bm z=\bm x(d_x,e_x)=\bm y(d_y,e_y)$.
If $d_x\le d_y$, then $d_x<e_x\le d_y$ and $d_x\le e_y<d_y$.
\end{enumerate}
\end{lemma}

We now use the condition $\bm x\in\mathcal A_{2,N}$ to estimate
$N_a(\bm z_I)$ and $N_1(\bm g(\bm z)_I)$ for a common output $\bm z$.

\begin{lemma}\label{lem:binrelations}
With the parameters as in Construction \ref{con:bchecks}, let $\bm x\in\mathcal A_{2,N}$ and
$\bm z\in\mathcal D_2(\bm x)\cup\mathcal B_{\rm DS}(\bm x)$.
Then for any interval $I\subseteq[|\bm z|]$ and any $a\in\Sigma$, we have
\begin{equation}\label{eq:editdensity}
\bigl|N_a(\bm z_I)-|I|/2\bigr|\le4\varepsilon|I|+5h,\qquad
\bigl|N_1(\bm g(\bm z)_I)-|I|/8\bigr|\le3\varepsilon|I|+4h .
\end{equation}
\end{lemma}
\begin{IEEEproof}
For an interval $J\subseteq[N]$, set $J_1=J\cap[N-w]$,
$J_2=J\cap[N-w+1,N]$, and $u=|J_2|\le w$.
The bounds $0\le N_a(\bm x_{J_2})\le u$ and
$0\le N_1(\bm g(\bm x)_{J_2})\le\lceil u/3\rceil$ imply that
$|N_a(\bm x_{J_2})-u/2|\le u/2$ and
$|N_1(\bm g(\bm x)_{J_2})-u/8|
\le\max\{u/8,\lceil u/3\rceil-u/8\}\le5u/24+2/3$.
Using the definition of $\mathcal A_{2,N}$ on $J_1$
and the identity $N_0(\bm x_{J_1})=|J_1|-N_1(\bm x_{J_1})$, we obtain
\begin{align*}
\bigl|N_a(\bm x_J)-|J|/2\bigr|
&\le\bigl|N_a(\bm x_{J_1})-|J_1|/2\bigr|+u/2
\le4(\varepsilon|J|+h)+w/2,\\
\bigl|N_1(\bm g(\bm x)_J)-|J|/8\bigr|
&\le\bigl|N_1(\bm g(\bm x)_{J_1})-|J_1|/8\bigr|+5u/24+2/3
\le3(\varepsilon|J|+h)+3/4+5w/24+2/3 .
\end{align*}

Now fix a nonempty interval $I=[i,i+l-1]\subseteq[|\bm z|]$.
Suppose that $z_i$ and $z_{i+l-1}$ come from positions
$u_1$ and $u_2$ in $\bm x$, respectively. Set $J=[u_1,u_2]$.
Then $0\le |J|-l\le2$ and $d_E(\bm x_J,\bm z_I)\le2$. Deleting $a$ or $\bar a$
changes $N_a(\bm x_J)-|J|/2$ by $-1/2$ or $1/2$, respectively.
A substitution changes it by $1$ or $-1$. Thus,
\begin{equation*}
\left|N_a(\bm z_I)-l/2\right|
\le\left|N_a(\bm x_J)-|J|/2\right|+2
\le4(\varepsilon(l+2)+h)+w/2+2\le4\varepsilon l+5h .
\end{equation*}
To prove the second bound, observe that for $3\le j\le |J|$,
$\bm g(\bm x_J)_j=\bm g(\bm x)_{u_1+j-1}$. Hence,
$N_1(\bm g(\bm x)_J)-N_1(\bm g(\bm x_J))
=N_1(\bm g(\bm x)_{J\cap[u_1,u_1+1]})\in\{0,1\}$.
Similarly, $N_1(\bm g(\bm z)_I)-N_1(\bm g(\bm z_I))\in\{0,1\}$.
By Lemma \ref{lem:pattern}, we obtain
\begin{align*}
|N_1(\bm g(\bm z)_I)-N_1(\bm g(\bm x)_J)|
&\le|N_1(\bm g(\bm z_I))-N_1(\bm g(\bm x_J))|+1\le3,\\
\bigl|N_1(\bm g(\bm z)_I)-l/8\bigr|
&\le\bigl|N_1(\bm g(\bm x)_J)-|J|/8\bigr|+3+(|J|-l)/8\\
&\le3(\varepsilon(l+2)+h)+3/4+5w/24+2/3+3+2/8\le3\varepsilon l+4h ,
\end{align*}
where we have used $w=h+7$ and $h\ge14$. When $I=\emptyset$,
both left-hand sides of \eqref{eq:editdensity} are zero.
\end{IEEEproof}

In the proofs of Lemmas \ref{lem:binarydd} and \ref{lem:binaryds},
we use $\bm x\in\mathcal A_{2,N}$ only to establish
\eqref{eq:editdensity} for a common output $\bm z$. Once $\bm z$ is fixed,
we may interchange $\bm x$ and $\bm y$ to assume that
$d_x\le d_y$, even if $\bm y\notin\mathcal A_{2,N}$.

By Lemma \ref{lem:pattern}, a deletion or substitution changes
$N_1(\bm g(\bm x))$ by at most one. In both proofs, we use
\eqref{eq:single} to expand $\operatorname{VT}^{(1)}(\bm g(\bm y))
-\operatorname{VT}^{(1)}(\bm g(\bm x))=0$.
For two deletions, let $L=(d_y+d'_y-d_x-d'_x)/2$.
The two sums of $\bm g(\bm z)_i$ contain
$(d_y-d_x)+(d'_y-d'_x)=2L$ terms. Thus, we compare $2L/8=L/4$
with $kL$ for some $k\in\mathbb Z$.
Note that $|kL-L/4|=L/4$ if $k=0$ and $|kL-L/4|\ge3L/4$ otherwise.
For one deletion and one substitution, let $L=d_y-d_x$.
In this case, estimates on $|e_x-e_y|$ and $(e_x+e_y)/2$
allow us to compare $L/8$ with $kL/4$. Here $|kL/4-L/8|\ge L/8$ for every $k\in\mathbb Z$.
In both cases, we show that $\lambda(\bm x,\bm y)>D$ contradicts
the corresponding lower bound.

\subsection{The Proof of Lemma \ref{lem:binarydd}}
\begin{IEEEproof}
Fix $\bm z\in\mathcal D_2(\bm x)\cap\mathcal D_2(\bm y)$. Denote the two pairs
of deletion positions by $d_x<d'_x$ and $d_y<d'_y$.
Without loss of generality, assume that $d_x\le d_y$.
By Lemmas \ref{lem:binlift} and \ref{lem:bindel}(i),
$d_x<d'_x\le d_y<d'_y$ and $x_{d_x}+x_{d'_x}=y_{d_y}+y_{d'_y}=1$.
Thus, $x_i=y_i$ for $i\in[N]\setminus[d_x,d'_y]$ and hence
$\lambda(\bm x,\bm y)\le d'_y-d_x+1$. It suffices to show that $d'_y-d_x<D$.

Suppose to the contrary that $M\triangleq d'_y-d_x\ge D$. Set $I_1=[d_x,d_y-1]$,
$I_2=[d'_x-1,d'_y-2]$, $\bar d_x=(d_x+d'_x)/2$,
$\bar d_y=(d_y+d'_y)/2$, and $L=\bar d_y-\bar d_x$.
Apply Lemma \ref{lem:pattern} successively to the deletions at
$d_x$ in $\bm x$ and at $d'_x-1$ in $\bm x(d_x,0)$.
Let $\alpha_x\triangleq N_1(\bm g(\bm x))-N_1(\bm g(\bm x(d_x,0)))$
and $\alpha'_x\triangleq N_1(\bm g(\bm x(d_x,0)))-N_1(\bm g(\bm z))$.
Define $\alpha_y,\alpha'_y$ similarly. By Lemma \ref{lem:binlift},
$k\triangleq\alpha_x+\alpha'_x=N_1(\bm g(\bm x))-N_1(\bm g(\bm z))
=N_1(\bm g(\bm y))-N_1(\bm g(\bm z))=\alpha_y+\alpha'_y\in\mathbb Z$.
Let $\ell_x=d'_x-d_x$ and $\ell_y=d'_y-d_y$.
By Lemma \ref{lem:binlift} and \eqref{eq:single}, we obtain
\begin{align}
0&=\operatorname{VT}^{(1)}(\bm g(\bm y))-\operatorname{VT}^{(1)}(\bm g(\bm x))\notag\\
&=\bigl(\operatorname{VT}^{(1)}(\bm g(\bm y))-\operatorname{VT}^{(1)}(\bm g(\bm z))\bigr)
-\bigl(\operatorname{VT}^{(1)}(\bm g(\bm x))-\operatorname{VT}^{(1)}(\bm g(\bm z))\bigr)\notag\\
&=-\sum_{j=1}^2\sum_{i\in I_j}\bm g(\bm z)_i
+kL+\tfrac{\ell_y}2(\alpha'_y-\alpha_y)-\tfrac{\ell_x}2(\alpha'_x-\alpha_x)+E,
\label{eq:ddtau}
\end{align}
where $|E|\le8$. Indeed, $d'_x-1\ge d_x$ implies
$\bm g(\bm x(d_x,0))_i=\bm g(\bm z)_i$ for $i<d_x$. Hence,
$\sum_{i=d_x}^{N-1}\bm g(\bm x(d_x,0))_i-\sum_{i=d_x}^{N-2}\bm g(\bm z)_i
=N_1(\bm g(\bm x(d_x,0)))-N_1(\bm g(\bm z))=\alpha'_x$.
Applying \eqref{eq:single} to the two deletions, we obtain
\begin{align*}
\operatorname{VT}^{(1)}(\bm g(\bm x))-\operatorname{VT}^{(1)}(\bm g(\bm z))
&=\sum_{i=d_x}^{N-2}\bm g(\bm z)_i+
\sum_{i=d'_x-1}^{N-2}\bm g(\bm z)_i
+\alpha'_x+d_x\alpha_x+(d'_x-1)\alpha'_x+E_x\\
&=\sum_{i=d_x}^{N-2}\bm g(\bm z)_i+
\sum_{i=d'_x-1}^{N-2}\bm g(\bm z)_i
+k\bar d_x+\tfrac{\ell_x}2(\alpha'_x-\alpha_x)+E_x,
\end{align*}
where $|E_x|\le4$ and the last equality follows from
$d_x\alpha_x+d'_x\alpha'_x
=\bar d_x(\alpha_x+\alpha'_x)+\ell_x(\alpha'_x-\alpha_x)/2$.
In subtracting the expression for $\bm x$ from that for $\bm y$,
we use
$\sum_{i=d_y}^{N-2}\bm g(\bm z)_i-\sum_{i=d_x}^{N-2}\bm g(\bm z)_i
=-\sum_{i\in I_1}\bm g(\bm z)_i$ and
$\sum_{i=d'_y-1}^{N-2}\bm g(\bm z)_i-\sum_{i=d'_x-1}^{N-2}\bm g(\bm z)_i
=-\sum_{i\in I_2}\bm g(\bm z)_i$.
This gives \eqref{eq:ddtau} with $E=E_y-E_x$ and
$|E|\le|E_y|+|E_x|\le8$.
Since $|I_1|+|I_2|=(d_y-d_x)+(d'_y-d'_x)=2L$, \eqref{eq:editdensity} implies
\begin{equation}\label{eq:ddpattern}
\left|\sum_{j=1}^2\sum_{i\in I_j}\bm g(\bm z)_i-L/4\right|
\le3\varepsilon(|I_1|+|I_2|)+8h=6\varepsilon L+8h .
\end{equation}
Here each $i\in I_1\cap I_2$ is counted twice.

\emph{Bounding $d'_x-d_x$ and $d'_y-d_y$.}
By Lemma \ref{lem:pattern}, $|\alpha'_x-\alpha_x|\le2$ and
$|\alpha'_y-\alpha_y|\le2$. Combining \eqref{eq:ddtau} with
\eqref{eq:ddpattern}, we obtain
\begin{equation*}
\left|k-\frac14\right|L
\le\left|\frac{\ell_y}2(\alpha'_y-\alpha_y)
-\frac{\ell_x}2(\alpha'_x-\alpha_x)\right|+8+6\varepsilon L+8h
\le\ell_x+\ell_y+8+6\varepsilon L+8h .
\end{equation*}
Taking $f(i)=(i-c)^2$ with $c\in\mathbb R$ in Lemma \ref{lem:binlift}
will give $\max\{\ell_x,\ell_y\}<20\varepsilon L$ and $L>300h$.
For $k\ne0$, these bounds suffice since $|k-1/4|\ge3/4$.
When $k=0$, however, $|k-1/4|=1/4<40\varepsilon$, so we need
a sharper bound than $\ell_x+\ell_y<40\varepsilon L$.
In this case, $\alpha_x=-\alpha'_x$ and $\alpha_y=-\alpha'_y$.
If $\alpha'_x\alpha'_y\ne0$, we use $f(i)=i$ to estimate
$|\ell_y\alpha'_y-\ell_x\alpha'_x|$.

For $i\in[N-2]$, the two representations of the common output give
\begin{equation*}
z_i=\begin{cases}
x_i,& i\in[1,d_x-1],\\
x_{i+1},& i\in[d_x,d'_x-2],\\
x_{i+2},& i\in[d'_x-1,N-2],
\end{cases}
\qquad
z_i=\begin{cases}
y_i,& i\in[1,d_y-1],\\
y_{i+1},& i\in[d_y,d'_y-2],\\
y_{i+2},& i\in[d'_y-1,N-2].
\end{cases}
\end{equation*}
As $d_x<d'_x\le d_y<d'_y$, we have
$\ind{i\ge d_x}-\ind{i\ge d_y}=\ind{i\in I_1}$ and
$\ind{i\ge d'_x-1}-\ind{i\ge d'_y-1}=\ind{i\in I_2}$.
For $i\in I_1\cap I_2$, note that $z_i=x_{i+2}=y_i$ and
$f(i+2)-f(i)=(f(i+1)-f(i))+(f(i+2)-f(i+1))$.
Writing $x_i-y_i=(x_i-1/2)-(y_i-1/2)$ and applying
Lemma \ref{lem:binlift}, we obtain
\begin{align*}
0=\sum_{i=1}^N f(i)(x_i-y_i)
&=\sum_{i\in\{d_x,d'_x\}}f(i)(x_i-1/2)
-\sum_{i\in\{d_y,d'_y\}}f(i)(y_i-1/2)\\
&\quad+\sum_{j=1}^2\sum_{i\in I_j}
\bigl(f(i+j)-f(i+j-1)\bigr)(z_i-1/2).
\end{align*}
Let $\sigma_x=2x_{d'_x}-1$ and $\sigma_y=2y_{d'_y}-1$.
Since $x_{d'_x}-1/2=-(x_{d_x}-1/2)=\sigma_x/2$,
$\sum_{i\in\{d_x,d'_x\}}f(i)(x_i-1/2)=\sigma_x(f(d'_x)-f(d_x))/2$.
Similarly, $\sum_{i\in\{d_y,d'_y\}}f(i)(y_i-1/2)
=\sigma_y(f(d'_y)-f(d_y))/2$.
For $f(i)=(i-c)^2$, we have
$f(d'_x)-f(d_x)=(d'_x-d_x)(d'_x+d_x-2c)=2\ell_x(\bar d_x-c)$
and $f(i+j)-f(i+j-1)=2(i+j-1/2-c)$.
Substituting $f(i)=i$ and $f(i)=(i-c)^2$ into the weighted sum
gives, respectively,
\begin{gather}
0=(\sigma_x\ell_x-\sigma_y\ell_y)/2+\sum_{j=1}^2\sum_{i\in I_j}(z_i-1/2),
\label{eq:ddfirst}\\
0=\sigma_x\ell_x(\bar d_x-c)-\sigma_y\ell_y(\bar d_y-c)
+\sum_{j=1}^2\sum_{i\in I_j}2(i+j-1/2-c)(z_i-1/2).
\label{eq:binddquad}
\end{gather}
For $i\in I_j$, write $w_{j,i}=2(i+j-1/2-c)$.
To eliminate the term involving $\ell_y$ in \eqref{eq:binddquad}, take $c=\bar d_y$.
Then $\bar d_x-c=-L$ and $\bar d_y-c=0$. As $|\sigma_x|=1$,
$\ell_x L=|\sum_{j=1}^2\sum_{i\in I_j}w_{j,i}(z_i-1/2)|$.
Similarly, taking $c=\bar d_x$ eliminates the term involving $\ell_x$
and gives $\ell_y L=|\sum_{j=1}^2\sum_{i\in I_j}w_{j,i}(z_i-1/2)|$.
By \eqref{eq:editdensity}, $|\sum_{i\in I}(z_i-1/2)|
\le4\varepsilon|I|+5h$
for every subinterval $I$ of $I_j$.
Since $w_{j,i}$ increases with $i$, Lemma \ref{lem:affine} yields
\begin{equation*}
\left|\sum_{i\in I_j}w_{j,i}(z_i-1/2)\right|
\le4\varepsilon\sum_{i\in I_j}|w_{j,i}|
+5h\left(\max_{i\in I_j}(w_{j,i})_+
+\max_{i\in I_j}(-w_{j,i})_+\right).
\end{equation*}
For $j=1,2$, let $(u,v)$ denote $(d_x,d_y)$ and $(d'_x,d'_y)$,
respectively. To bound the first term, observe that as $i$ ranges
over $I_j$, the points $i+j-1/2$ are the midpoints of the $v-u$
unit intervals from $u$ to $v$. By convexity, the average of $|t-c|$
over each unit interval is at least its value at the midpoint,
and its average from $u$ to $v$ is at most $(|u-c|+|v-c|)/2$. Hence,
\begin{equation*}
\sum_{i\in I_j}|w_{j,i}|
=2\sum_{i\in I_j}|i+j-1/2-c|
\le2\int_u^v|t-c|\,dt
\le(v-u)(|u-c|+|v-c|).
\end{equation*}
When $c=\bar d_y$, the last factor is
$2\bar d_y-d_x-d_y=M$ on $I_1$ and
$d'_y-d'_x=M-\ell_x$ on $I_2$.
When $c=\bar d_x$, it is $d_y-d_x=M-\ell_y$ on $I_1$ and
$d'_x+d'_y-2\bar d_x=M$ on $I_2$.
In all four cases, we obtain $\sum_{i\in I_j}|w_{j,i}|\le M|I_j|$.

For the second term, $2(u-c)\le w_{j,i}\le2(v-c)$ implies
$\max_{i\in I_j}(w_{j,i})_++\max_{i\in I_j}(-w_{j,i})_+
\le2(v-c)_++2(c-u)_+$.
When $c=\bar d_y$, this bound is
$2(\bar d_y-d_x)=2M-\ell_y$ on $I_1$ and
$2(d'_y-\bar d_y)+2(\bar d_y-d'_x)=2(M-\ell_x)$ on $I_2$.
Evaluating the bound for both midpoints and using
$2L=2M-\ell_x-\ell_y$, we obtain
\begin{equation*}
\begin{array}{c|ccc}
2(v-c)_++2(c-u)_+ & I_1 & I_2 & \text{sum}\\ \hline
c=\bar d_y & 2M-\ell_y & 2(M-\ell_x) & 4L+\ell_y\\
c=\bar d_x & 2(M-\ell_y) & 2M-\ell_x & 4L+\ell_x
\end{array}\revadd{.}
\end{equation*}
By the triangle inequality and $|I_1|+|I_2|=2L$, the first row yields
\begin{equation*}
\ell_x L\le\sum_{j=1}^2\left|\sum_{i\in I_j}
w_{j,i}(z_i-1/2)\right|
\le4\varepsilon M(|I_1|+|I_2|)+5h(4L+\ell_y)
=8\varepsilon ML+5h(4L+\ell_y).
\end{equation*}
Similarly, the second row gives $\ell_y L\le8\varepsilon ML+5h(4L+\ell_x)$.

To show that $\max\{\ell_x,\ell_y\}<20\varepsilon L$ and $L>300h$,
it suffices to prove $r\triangleq\max\{\ell_x,\ell_y\}/L<20\varepsilon$.
Indeed, $\ell_x+\ell_y\le M$ implies $L=M-(\ell_x+\ell_y)/2\ge M/2>0$.
If $r<20\varepsilon$, then
$M/L=1+(\ell_x+\ell_y)/(2L)\le1+r<1+20\varepsilon<345/300$,
which together with $M\ge345h$ gives $L>300h$.

Combining the bounds on $\ell_x L$ and $\ell_y L$ gives
$L\max\{\ell_x,\ell_y\}\le8\varepsilon ML+5h(4L+\max\{\ell_x,\ell_y\})$.
Dividing by $L^2$ yields $r\le8\varepsilon M/L+5(h/L)(4+r)$.
Since $M/L\le1+r$ and $h/L=(h/M)(M/L)\le(1+r)/345$, we have
\begin{equation*}
r\le(1+r)\left(8\varepsilon+\frac{5(4+r)}{345}\right),
\qquad
\frac{r}{1+r}-\frac{5(4+r)}{345}\le8\varepsilon .
\end{equation*}
Here $0\le r\le M/L\le2$. The left-hand side of the second inequality
is increasing on $[0,2]$, as $1/(1+r)^2-5/345>0$.
At $r=20\varepsilon$, its value is $7/57-3/50>8\varepsilon$.
Thus, $r<20\varepsilon$ and hence $L>300h$.

\emph{Returning to \eqref{eq:ddtau}.}
When $k\ne0$, we have $|k-1/4|\ge3/4$. In view of $\ell_x+\ell_y<40\varepsilon L$
and $L>300h\ge4200$, \eqref{eq:ddtau} and \eqref{eq:ddpattern} give
$3L/4\le |k-1/4|L\le\ell_x+\ell_y+8+6\varepsilon L+8h
<(46\varepsilon+8/4200+8/300)L<3L/4$, a contradiction.

It remains to consider $k=0$.
Substituting $\alpha_x=-\alpha'_x$ and $\alpha_y=-\alpha'_y$ into \eqref{eq:ddtau}
and applying \eqref{eq:ddpattern}, we obtain
$L/4\le|\ell_y\alpha'_y-\ell_x\alpha'_x|+8+6\varepsilon L+8h$.

Recall that $x_{d_x}+x_{d'_x}=1$ and $\sigma_x=2x_{d'_x}-1$.
If $x_{d'_x}=1$, then $x_{d_x}=0$. By Lemma \ref{lem:pattern},
$\alpha_x\ge0$ and hence $\alpha'_x=-\alpha_x\in\{-1,0\}$.
If $x_{d'_x}=0$, then $\bm x(d_x,0)_{d'_x-1}=0$, so
$\alpha'_x\in\{0,1\}$. Thus, $\alpha'_x\in\{0,-\sigma_x\}$
and, similarly, $\alpha'_y\in\{0,-\sigma_y\}$.
When $\alpha'_x\alpha'_y=0$, we have
$|\ell_y\alpha'_y-\ell_x\alpha'_x|\le\max\{\ell_x,\ell_y\}<20\varepsilon L$.
Otherwise, by \eqref{eq:ddfirst} and \eqref{eq:editdensity},
$|\ell_y\alpha'_y-\ell_x\alpha'_x|
=|\sigma_x\ell_x-\sigma_y\ell_y|
=2|\sum_{j=1}^2\sum_{i\in I_j}(z_i-1/2)|
\le2(4\varepsilon(|I_1|+|I_2|)+10h)=4(4\varepsilon L+5h)$.
In either case, combining the bound with \eqref{eq:ddtau}
and \eqref{eq:ddpattern} gives
\begin{equation*}
\frac14\le\frac{|\ell_y\alpha'_y-\ell_x\alpha'_x|+8}{L}+6\varepsilon+\frac{8h}{L}
\le\max\{20\varepsilon,4(4\varepsilon+5/300)\}+6\varepsilon+\frac8{300}+\frac8{4200}=\frac{2617}{10500}<\frac14 .
\end{equation*}
This contradiction implies that $d'_y-d_x<D$. Therefore,
$\lambda(\bm x,\bm y)\le d'_y-d_x+1\le D$.
\end{IEEEproof}

\subsection{The Proof of Lemma \ref{lem:binaryds}}
As in the proof of Lemma \ref{lem:binarydd}, we use the equality
$\operatorname{VT}^{(1)}(\bm g(\bm x))=\operatorname{VT}^{(1)}(\bm g(\bm y))$.

\begin{IEEEproof}
Fix $\bm z\in\mathcal B_{\rm DS}(\bm x)\cap\mathcal B_{\rm DS}(\bm y)$.
By Lemmas \ref{lem:binlift} and \ref{lem:bindel}(ii), we may interchange
$\bm x$ and $\bm y$ if necessary and write
$\bm z=\bm x(d_x,e_x)=\bm y(d_y,e_y)$, where
$d_x<e_x\le d_y$, $d_x\le e_y<d_y$, $x_{d_x}=y_{d_y}$, and
$x_{e_x}=y_{e_y}$. Thus, $x_i=y_i$ for $i\in[N]\setminus[d_x,d_y]$
and hence $\lambda(\bm x,\bm y)\le d_y-d_x+1$. It suffices to show that $d_y-d_x<D$.

Suppose to the contrary that $L\triangleq d_y-d_x\ge D$ and set $I_1=[d_x,d_y-1]$.
Write $\bm x(0,e_x)\triangleq\bm x_{[1,e_x-1]}\overline{x_{e_x}}\bm x_{[e_x+1,N]}$
and define $\bm y(0,e_y)$ similarly. We apply \eqref{eq:single}
to the substitution at $e_x$ followed by the deletion at $d_x$.
Let $\beta_x\triangleq N_1(\bm g(\bm x))-N_1(\bm g(\bm x(0,e_x)))$
and $\alpha_x\triangleq N_1(\bm g(\bm x(0,e_x)))-N_1(\bm g(\bm z))$.
Define $\beta_y,\alpha_y$ in the same way. By Lemma \ref{lem:binlift},
$\alpha_x+\beta_x=N_1(\bm g(\bm x))-N_1(\bm g(\bm z))
=N_1(\bm g(\bm y))-N_1(\bm g(\bm z))=\alpha_y+\beta_y$.
It follows from $d_y=d_x+L$ and Lemma \ref{lem:binlift} that
\begin{align}
0&=\operatorname{VT}^{(1)}(\bm g(\bm y))-\operatorname{VT}^{(1)}(\bm g(\bm x))\notag\\
&=\bigl(\operatorname{VT}^{(1)}(\bm g(\bm y))-\operatorname{VT}^{(1)}(\bm g(\bm z))\bigr)
-\bigl(\operatorname{VT}^{(1)}(\bm g(\bm x))-\operatorname{VT}^{(1)}(\bm g(\bm z))\bigr)\notag\\
&=-\sum_{i\in I_1}\bm g(\bm z)_i+d_y\alpha_y+e_y\beta_y-d_x\alpha_x-e_x\beta_x+E\notag\\
&=-\sum_{i\in I_1}\bm g(\bm z)_i+L\alpha_y+
(e_y-d_x)\beta_y-(e_x-d_x)\beta_x+E,
\label{eq:dstau}
\end{align}
where $|E|\le8$. Indeed, by \eqref{eq:single}, the substitution
at $e_x$ gives
$\operatorname{VT}^{(1)}(\bm g(\bm x))-\operatorname{VT}^{(1)}(\bm g(\bm x(0,e_x)))=e_x\beta_x+E_1$,
and the deletion at $d_x$ gives
$\operatorname{VT}^{(1)}(\bm g(\bm x(0,e_x)))-\operatorname{VT}^{(1)}(\bm g(\bm z))
=\sum_{i=d_x}^{N-1}\bm g(\bm z)_i+d_x\alpha_x+E_2$,
where $|E_1|,|E_2|\le2$. Adding these two equalities yields
\begin{equation*}
\operatorname{VT}^{(1)}(\bm g(\bm x))-\operatorname{VT}^{(1)}(\bm g(\bm z))
=\sum_{i=d_x}^{N-1}\bm g(\bm z)_i+d_x\alpha_x+e_x\beta_x+E_x,
\end{equation*}
where $E_x=E_1+E_2$ and $|E_x|\le4$.
The difference between the two sums for $\bm y$ and $\bm x$ is
$\sum_{i=d_y}^{N-1}\bm g(\bm z)_i-\sum_{i=d_x}^{N-1}\bm g(\bm z)_i
=-\sum_{i\in I_1}\bm g(\bm z)_i$, and the error term
$E=E_y-E_x$ satisfies $|E|\le8$.
The last equality in \eqref{eq:dstau} follows from
$d_x(\alpha_y+\beta_y-\alpha_x-\beta_x)=0$.

By \eqref{eq:editdensity} and $|I_1|=L$, we have
$|\sum_{i\in I_1}\bm g(\bm z)_i-L/8|\le3\varepsilon L+4h$.
Thus, for any $k\in\mathbb Z$, \eqref{eq:dstau} implies
\begin{equation*}
\frac L8\le\frac{|2k-1|L}8=\left|\frac{kL}4-\frac L8\right|
\le\left|L\alpha_y+(e_y-d_x)\beta_y-(e_x-d_x)\beta_x-\frac{kL}4\right|
+8+3\varepsilon L+4h .
\end{equation*}
To choose $k$, we show that $|e_x-e_y|$ is close to $L/2$
and that $(e_x+e_y)/2$ is close to $d_x+L/2$.

\emph{The distance between $e_x$ and $e_y$.}
For $i\in[N-1]$, the two representations of $\bm z$ yield
\begin{equation*}
z_i=\begin{cases}
x_i,&i<d_x,\\
\overline{x_{e_x}},&i=e_x-1,\\
x_{i+1},&i\ge d_x,\ i\ne e_x-1,
\end{cases}
\qquad
z_i=\begin{cases}
y_i,&i<d_y,\ i\ne e_y,\\
\overline{y_{e_y}},&i=e_y,\\
y_{i+1},&i\ge d_y.
\end{cases}
\end{equation*}
Thus, for any polynomial $f$ of degree at most two,
$\sum_{i=1}^N f(i)x_i-\sum_{i=1}^{N-1}f(i)z_i
=f(d_x)x_{d_x}+\sum_{i=d_x}^{N-1}(f(i+1)-f(i))z_i
+f(e_x)(x_{e_x}-\overline{x_{e_x}})$ and
$\sum_{i=1}^N f(i)y_i-\sum_{i=1}^{N-1}f(i)z_i
=f(d_y)y_{d_y}+\sum_{i=d_y}^{N-1}(f(i+1)-f(i))z_i
+f(e_y)(y_{e_y}-\overline{y_{e_y}})$.
As $x_{d_x}=y_{d_y}$, we have
$f(d_x)x_{d_x}-f(d_y)y_{d_y}
=(f(d_x)-f(d_y))x_{d_x}=-\sum_{i\in I_1}(f(i+1)-f(i))x_{d_x}$.
Subtracting the second identity from the first and using $x_{e_x}=y_{e_y}$ and Lemma \ref{lem:binlift}, we obtain
\begin{equation}\label{eq:bindspos}
0=\sum_{i=1}^N f(i)(x_i-y_i)
=\sum_{i\in I_1}\bigl(f(i+1)-f(i)\bigr)(z_i-x_{d_x})
+(f(e_x)-f(e_y))(x_{e_x}-\overline{x_{e_x}}).
\end{equation}
Observe that for $i\in I_1$, $z_i-x_{d_x}=(\overline{x_{d_x}}-x_{d_x})
\ind{z_i=\overline{x_{d_x}}}$.
Taking $f(i)=i$ in \eqref{eq:bindspos} yields
$(\overline{x_{d_x}}-x_{d_x})N_{\overline{x_{d_x}}}(\bm z_{I_1})
=\sum_{i\in I_1}(z_i-x_{d_x})
=(e_y-e_x)(x_{e_x}-\overline{x_{e_x}})$.
Since $|\overline{x_{d_x}}-x_{d_x}|=|x_{e_x}-\overline{x_{e_x}}|=1$,
taking absolute values gives $M\triangleq|e_x-e_y|=N_{\overline{x_{d_x}}}(\bm z_{I_1})$.
It follows from \eqref{eq:editdensity} and $L\ge345h$ that
$|M-L/2|\le4\varepsilon L+5h\le(4\varepsilon+5/345)L$.
In particular, $M\ge(1/2-4\varepsilon-5/345)L>0$.

\emph{The midpoint of $e_x$ and $e_y$.}
To eliminate the term involving $f(e_x)-f(e_y)$, take
$f(i)=(i-e_x)(i-e_y)$ in \eqref{eq:bindspos}.
Then $f(e_x)=f(e_y)=0$ and $f(i+1)-f(i)=2i+1-e_x-e_y$.
Substituting into \eqref{eq:bindspos} and dividing by
$\overline{x_{d_x}}-x_{d_x}$, we obtain
$\sum_{i\in I_1}(2i+1-e_x-e_y)\ind{z_i=\overline{x_{d_x}}}=0$.
The indicators sum to $M>0$, and the $i$th bit of
$\bm z_{I_1}$ is $z_{d_x+i-1}$ for $i\in[L]$. Thus,
\begin{equation*}
\frac{e_x+e_y}{2}
=\frac1M\sum_{i\in I_1}(i+1/2)\ind{z_i=\overline{x_{d_x}}}
=\frac1M\sum_{i=1}^L(i+d_x-1/2)\ind{z_{d_x+i-1}=\overline{x_{d_x}}}
=d_x-\frac12+\frac1M\sum_{i=1}^L i\ind{z_{d_x+i-1}=\overline{x_{d_x}}}.
\end{equation*}
Let $\Delta=(e_x+e_y)/2-(d_x+L/2)$. Subtracting
$d_x+L/2=d_x-1/2+(L+1)/2$ from both sides and multiplying by $M$ yields
\begin{equation*}
M\Delta=\sum_{i=1}^L i\ind{z_{d_x+i-1}=\overline{x_{d_x}}}-\frac{L+1}{2}M
=\sum_{i=1}^L\left(i-\frac{L+1}{2}\right)
  \left(\ind{z_{d_x+i-1}=\overline{x_{d_x}}}-\frac12\right),
\end{equation*}
where the last equality follows from $\sum_{i=1}^L(i-(L+1)/2)=0$.

\emph{Bounding the error in \eqref{eq:dstau}.}
Let $\sigma=(e_y-e_x)/M\in\{-1,1\}$. Then
$e_y-d_x=(e_x+e_y)/2-d_x+(e_y-e_x)/2=L/2+\Delta+\sigma M/2$
and $e_x-d_x=L/2+\Delta-\sigma M/2$.
Substituting these expressions into \eqref{eq:dstau} and writing
$M/2=L/4+(M-L/2)/2$, we obtain
\begin{align*}
L\alpha_y+(e_y-d_x)\beta_y-(e_x-d_x)\beta_x
&=L\alpha_y+(\beta_y-\beta_x)(L/2+\Delta)
+\sigma(\beta_y+\beta_x)M/2\\
&=L\alpha_y+\frac L2(\beta_y-\beta_x)+\frac{\sigma L}4(\beta_y+\beta_x)\\
&\quad+(\beta_y-\beta_x)\Delta+\sigma(\beta_y+\beta_x)(M-L/2)/2.
\end{align*}
The sum of the first three terms in the last expression is
$\tfrac L4\bigl(4\alpha_y+2(\beta_y-\beta_x)+\sigma(\beta_y+\beta_x)\bigr)$.
We therefore take $k=4\alpha_y+2(\beta_y-\beta_x)+\sigma(\beta_y+\beta_x)\in\mathbb Z$.
By Lemma \ref{lem:pattern},
$|\beta_y-\beta_x|+|\beta_y+\beta_x|
=2\max\{|\beta_x|,|\beta_y|\}\le2$.
It follows that
\begin{align*}
\left|L\alpha_y+(e_y-d_x)\beta_y-(e_x-d_x)\beta_x-kL/4\right|
&\le|\beta_y-\beta_x||\Delta|+|\beta_y+\beta_x||M-L/2|/2\\
&\le (|\beta_y-\beta_x|+|\beta_y+\beta_x|)
\max\{|\Delta|,|M-L/2|/2\}\\
&\le\max\{2|\Delta|,|M-L/2|\}.
\end{align*}
We seek $0<u<1/2$ such that $|\Delta|<uL$. To ensure
$|M-L/2|<2uL$ and $2uL+3\varepsilon L+4h+8<L/8$,
it suffices to require
$4\varepsilon+5/345<2u$ and $2u+3\varepsilon+4/345+8/(345\cdot14)<1/8$,
since $L\ge345h$ and $h\ge14$.

For any interval $J\subseteq[L]$, \eqref{eq:editdensity} gives
$\bigl|\sum_{i\in J}(\ind{z_{d_x+i-1}=\overline{x_{d_x}}}-1/2)\bigr|
\le4\varepsilon|J|+5h$.
A direct application of Lemma \ref{lem:affine} to $M\Delta$ yields
$|M\Delta|\le4\varepsilon\sum_{i=1}^L|i-(L+1)/2|+5h(L-1)
=4\varepsilon\lfloor L^2/4\rfloor+5h(L-1)\le\varepsilon L^2+5hL$.
Together with $M\ge(1/2-4\varepsilon-5/345)L$, this gives
$|\Delta|/L\le(\varepsilon+5/345)/(1/2-4\varepsilon-5/345)$.
However, the right-hand side exceeds $(1/8-3\varepsilon-4/345-8/(345\cdot14))/2$,
so this estimate does not suffice.

As the same indicators occur in $M\Delta$ and $M$,
we estimate the two quantities together. Since $M>0$,
$|\Delta|<uL$ holds if and only if $\pm M\Delta-uLM<0$ for both signs.
Substituting $M=L/2+\sum_{i=1}^L(\ind{z_{d_x+i-1}=\overline{x_{d_x}}}-1/2)$
and setting $w_i=\pm(i-(L+1)/2)-uL$, we obtain
\begin{equation}\label{eq:shift}
\pm M\Delta-uLM
=\sum_{i=1}^L w_i\left(\ind{z_{d_x+i-1}=\overline{x_{d_x}}}-\frac12\right)-uL^2/2 .
\end{equation}
For either sign, the $w_i$ are monotone and
$-(1/2+u)L\le w_i\le(1/2-u)L$. Hence,
$\max_i(w_i)_++\max_i(-w_i)_+\le(1/2-u)L+(1/2+u)L=L$.
The points $\pm(i-(L+1)/2)$ are the midpoints of the unit intervals
from $-L/2$ to $L/2$. By convexity of $|t-uL|$,
$\sum_{i=1}^L|w_i|\le\int_{-L/2}^{L/2}|t-uL|\,dt
=((L/2+uL)^2+(L/2-uL)^2)/2=(1/4+u^2)L^2$.
Applying Lemma \ref{lem:affine} to \eqref{eq:shift} yields
\begin{equation*}
\pm M\Delta-uLM\le4\varepsilon(1/4+u^2)L^2+5hL-uL^2/2
\le\bigl(4\varepsilon(1/4+u^2)+5/345-u/2\bigr)L^2 .
\end{equation*}
Thus, it suffices to impose the additional condition $4\varepsilon(1/4+u^2)+5/345<u/2$.
For $\varepsilon=7/1000$, the choice $u=11/250$ satisfies all three
inequalities. It follows that $\pm M\Delta-uLM<0$ for both signs
and hence $|\Delta|<uL$.

\emph{Returning to \eqref{eq:dstau}.}
We have shown that $\max\{2|\Delta|,|M-L/2|\}\le2uL$.
Combining this bound and $|\sum_{i\in I_1}\bm g(\bm z)_i-L/8|\le3\varepsilon L+4h$
with \eqref{eq:dstau}, we obtain
\begin{equation*}
\frac L8\le\left|\frac{kL}4-\frac L8\right|
\le2uL+8+3\varepsilon L+4h
\le\left(2u+3\varepsilon+\frac8{345\cdot14}+\frac4{345}\right)L=\frac{59047}{483000}L<\frac L8 .
\end{equation*}
This contradiction implies that $d_y-d_x<D$. Therefore,
$\lambda(\bm x,\bm y)\le d_y-d_x+1\le D$.
\end{IEEEproof}

\section{Encoding and Decoding}\label{sec:construction}
We present linear-time encoding and decoding algorithms based on
Construction \ref{con:bchecks}. For $\bm x\in\Sigma^N$, let $\Psi(\bm x)$ denote the tuple
$\bm s=(s_1,s_2,\bm t_0,\bm t_1,\beta_1,\beta_2,\beta_3)$ of residues in (i)--(iv). We map $\bm u\in\Sigma^K$ to a prefix $\bm x=\operatorname{enc}_1(\bm u)\in\mathcal A_{2,N}$ and protect
$\Psi(\bm x)$ with a single-edit correcting suffix. If $d_E(\bm x,\bm x')\le2$, then $\bm x'$ and $\Psi(\bm x)$
uniquely determine $\bm x$ by Theorem \ref{the:binary}.

When counting word operations, we assume that arithmetic operations
(including integer division), bitwise operations, and table lookups
on $O(\log n)$-bit words take constant time.

\subsection{Encoding}\label{sec:prepare}
\subsubsection{The Prefix Encoder}
Let $n,N,h,w$ be as in Lemma \ref{lem:admsize} and set $K=N-1$.
By Lemma \ref{lem:admsize}(iii), $|\mathcal A_{2,N}|\ge2^K$.
We construct an injective encoder
$\operatorname{enc}_1:\Sigma^{N-1}\to\mathcal A_{2,N}$ that maps
each information sequence $\bm u=u_1\cdots u_K\in\Sigma^K$ to
$\bm x=x_1\cdots x_N\in\mathcal A_{2,N}$.

\emph{Encoding one bit at a time.}
Only the first $N-w$ bits of $\bm x$ are subject to the two
balance constraints. It thus suffices to assign to each $\bm u$
a distinct pair $(\bm x_{[1,N-w]},J_{N-w})$ such that
$\bm x_{[1,N-w]}$ satisfies both constraints and $0\le J_{N-w}<2^w$.
We use the last $w$ bits of $\bm x$ to store $J_{N-w}$.

We read the first $w-1$ bits of $\bm u$ as the integer
$J_0\triangleq\sum_{r=1}^{w-1}u_r2^{w-1-r}$. At step $i\in[N-w]$,
we read $u_{w+i-1}$, output $x_i$, and update $J_{i-1}$ to $J_i$.
Thus
\begin{equation*}
\bm u=\underbrace{\operatorname{rep}_{w-1}(J_0)}_{w-1}\,
      \underbrace{u_w\cdots u_K}_{N-w},
\qquad
\bm x=\underbrace{x_1\cdots x_{N-w}}_{N-w}\,
      \underbrace{\operatorname{rep}_w(J_{N-w})}_{w}.
\end{equation*}
For every $0\le i\le N-w$, we require the mapping
$\bm u_{[1,w+i-1]}\longmapsto(\bm x_{[1,i]},J_i)$ to be injective.
Thus $J_i$ distinguishes information prefixes that produce the
same output prefix $\bm x_{[1,i]}$.

For the local balance constraints, take $\kappa,\delta,\xi$ as in
Lemma \ref{lem:admsize}. Initially, $\bm x_{[1,0]}=\epsilon$ and
$\eta_0=p_1(0)=\cdots=p_4(0)=0$.
Suppose we have obtained $(\bm x_{[1,i-1]},J_{i-1})$.
For $b\in\Sigma$ and $j\in[4]$, let $p'_j(b)$ be the value
of $p_j(i)$ obtained by appending $b$ to $\bm x_{[1,i-1]}$.
By \eqref{eq:increments} and \eqref{eq:state}, $p_j(i-1)$ and
$\eta_{i-1}$ determine both $p'_j(0)$ and $p'_j(1)$.
To meet the sufficient condition in Lemma \ref{lem:admsize}(i),
we exclude $b$ if $p'_j(b)\ge\delta$ for some $j\in[4]$.

Even when only one choice of $x_i$ is allowed, we must preserve
both $J_{i-1}$ and $u_{w+i-1}$. For each $\bm x_{[1,i]}$, let
$Q_i$ denote the number of integers allowed for $J_i$.
We take $J_i\in[0,Q_i-1]$, so $Q_i=0$ excludes this prefix.
For $b\in\Sigma$, denote by $Q_i(b)$ the value of $Q_i$ for
$\bm x_{[1,i-1]}b$. Once we choose $x_i$, we have
$Q_i=Q_i(x_i)$ and $p_j(i)=p'_j(x_i)$ for $j\in[4]$.

We represent $(J_{i-1},u_{w+i-1})$ by
$J\triangleq2J_{i-1}+u_{w+i-1}\in[0,2Q_{i-1}-1]$.
To accommodate all $2Q_{i-1}$ input pairs, we require
$Q_i(0)+Q_i(1)\ge2Q_{i-1}$.
We assign $[0,Q_i(0)-1]$ to $0$ and
$[Q_i(0),Q_i(0)+Q_i(1)-1]$ to $1$.
The bit $x_i$ indicates which interval contains $J$, and $J_i$
is the difference between $J$ and the left endpoint of that interval.
Thus
\begin{equation*}
(x_i,J_i)=
\begin{cases}
(0,J),&0\le J<Q_i(0),\\
(1,J-Q_i(0)),&Q_i(0)\le J<2Q_{i-1}.
\end{cases}
\end{equation*}
In either case, $0\le J_i<Q_i(x_i)$. As $\bm x_{[1,i-1]}$
determines $Q_i(0)$, we can recover $J=J_i+x_iQ_i(0)$ and hence
$J_{i-1}=\lfloor J/2\rfloor$ and $u_{w+i-1}=J\bmod2$.

\emph{Choosing $Q_i$.}
The preceding argument gives the following requirements.
\begin{enumerate}
\renewcommand{\labelenumi}{(\roman{enumi})}
\item $Q_0\ge2^{w-1}$ and $Q_{N-w}\le2^w$.
\item For every $i\in[N-w]$, $Q_i(0)+Q_i(1)\ge2Q_{i-1}$.
\item For every $i\in[N-w]$, $Q_i=0$ if $p_j(i)\ge\delta$ for some $j\in[4]$.
\end{enumerate}
Condition (i) accounts for the lengths of the initial and final
representations. Condition (ii) allows us to encode either input
bit, while (iii) excludes prefixes that fail the test in
Lemma \ref{lem:admsize}(i).

We start with $2^w$ values and deduct $\theta(p_j(i))$ for each
$j\in[4]$. To meet (iii), set $\theta(t)=2^w$ for $t\ge\delta$.
For $0\le t<\delta$, we use the exponential bound in
Lemma \ref{lem:admsize}(ii). Scaling $\xi^t$ by $2^w\xi^{-\delta}$
gives $2^w$ at $t=\delta$. We choose a nonnegative integer
$\theta(t)$ satisfying
\begin{equation}\label{eq:rounding}
0\le 2^w\xi^{t-\delta}-\theta(t)<2 .
\end{equation}
Thus $\theta(t)\le2^w\xi^{t-\delta}$ for every $t\ge0$.
Suppose $p_j(i-1)<\delta$ for all $j\in[4]$. Applying
Lemma \ref{lem:admsize}(ii) to $\bm x_{[1,i-1]}$ and
\eqref{eq:rounding} at $p_j(i-1)$ and $0$ gives
\begin{equation*}
\frac{\theta(p'_j(0))+\theta(p'_j(1))}{2}
\le\frac{2^w\xi^{-\delta}}2\bigl(\xi^{p'_j(0)}+\xi^{p'_j(1)}\bigr)
\le2^w\xi^{p_j(i-1)-\delta}+2^w\xi^{-\delta}
\le\theta(p_j(i-1))+\theta(0)+4 .
\end{equation*}
Summing over $j\in[4]$ and putting $c\triangleq4(\theta(0)+4)$ gives
\begin{equation*}
\frac12\sum_{b\in\Sigma}\sum_{j=1}^4\theta(p'_j(b))
\le\sum_{j=1}^4\theta(p_j(i-1))+c .
\end{equation*}
Condition (ii) requires the average of $Q_i(0)$ and $Q_i(1)$
to be at least $Q_{i-1}$. The preceding bound allows the total
deduction to increase by $c$ on average. To offset this increase,
we reserve $c$ values for each remaining step.
\revadd{After we write $i$ bits, $N-w-i$ steps remain.}
Accordingly, for $0\le i\le N-w$, we define
\begin{equation}\label{eq:capacity}
Q_i\triangleq\max\left\{0,\,2^w-\sum_{j=1}^4\theta(p_j(i))-(N-w-i)c\right\}.
\end{equation}
At step $i$, the reserve decreases by $(N-w-i+1)c-(N-w-i)c=c$.

\emph{Choice of parameters.}
Take $\kappa=\operatorname{lcm}(24,1000)=3000$, $\delta=\kappa h$,
and $\xi=3401/3400$. As $\kappa/24$ and $\kappa\varepsilon$ are
integers, \eqref{eq:increments} and \eqref{eq:state} give integer
values of $a_j(i)$ and $p_j(i)$. Moreover,
$\tfrac54\ln 2<3000/3401<\kappa\ln\xi<3000/3400<128\varepsilon$,
so $2^{5/4}\le\xi^\kappa\le e^{128\varepsilon}$ as required in
Lemma \ref{lem:admsize}.

To control the rounding error in \eqref{eq:rounding}, we use the
scale factor $4096=2^{12}>\xi/(\xi-1)$ and set $k_\delta=4096\cdot2^w$.
For $t=\delta-1,\ldots,0$, set $k_t=\lfloor k_{t+1}/\xi\rfloor$
and $\theta(t)=\lfloor k_t/4096\rfloor$.
Only these $\delta$ entries are stored. A lookup returns $2^w$
for $t\ge\delta$.

At step $i$ of Algorithm \ref{alg:prefix}, let
$a_j=\left.a_j(i)\right|_{x_i=0}$ for $j\in[4]$.
By \eqref{eq:increments}, $a_1=-a_2=-\kappa/8=-375$ and
$a_3=-a_4=(\kappa/3)(\gamma(\min\{\eta_{i-1}+1,2\})-\gamma(\eta_{i-1})-1/8)$.
For $\eta_{i-1}=0,1,2$, this gives $a_3=125,375,-125$, respectively.
For $b\in\Sigma$, using $\left.a_j(i)\right|_{x_i=1}=-a_j$
and $\kappa\varepsilon=21$ in \eqref{eq:state} gives
$p'_j(b)=\max\{0,p_j(i-1)+(1-2b)a_j-21\}$. Hence
$Q_i(b)=\max\{0,2^w-\sum_{j=1}^4\theta(p'_j(b))-(N-w-i)c\}$.
It suffices to compute $Q_i(0)$ to select $x_i$.
Indeed, if $Q_i(1)=0$, then $J<2Q_{i-1}\le Q_i(0)$ by (ii),
so $x_i=0$. If $Q_i(0)=0$, then $J\ge Q_i(0)$ and $x_i=1$.

\begin{algorithm}[H]
\caption{Prefix encoder $\operatorname{enc}_1$}\label{alg:prefix}
\begin{algorithmic}[1]
\Require $\bm u\in\Sigma^K$, $n$, $N=K+1\le n$, $h=\lceil\log n\rceil\ge14$, $w=h+7<N$, $\delta=3000h$.
\Ensure $\operatorname{enc}_1(\bm u)=\bm x\in\mathcal A_{2,N}$.
\State Set $k_\delta=4096\cdot2^w$ and $\theta(t)=2^w$ for $t\ge\delta$.
\For{$t=\delta-1,\ldots,0$}
  \State Set $k_t=\lfloor3400k_{t+1}/3401\rfloor$ and $\theta(t)=\lfloor k_t/4096\rfloor$.
\EndFor
\State Set $c=4(\theta(0)+4)$ and $\eta_0=p_1(0)=\cdots=p_4(0)=0$.
\State Set $J_0=\sum_{r=1}^{w-1}u_r2^{w-1-r}$.
\For{$i=1,\ldots,N-w$}
  \State Set $a_1=-a_2=-375$.
  \State Set $a_3=125$ if $\eta_{i-1}=0$, $a_3=375$ if $\eta_{i-1}=1$, and $a_3=-125$ if $\eta_{i-1}=2$. Set $a_4=-a_3$.
  \State For $j\in[4]$ and $b\in\Sigma$, set $p'_j(b)=\max\{0,p_j(i-1)+(1-2b)a_j-21\}$.
  \State Compute $Q_i(0)=\max\{0,2^w-\sum_{j=1}^4\theta(p'_j(0))-(N-w-i)c\}$.
  \State Set $J=2J_{i-1}+u_{w+i-1}$, $x_i=\ind{J\ge Q_i(0)}$, and $J_i=J-x_iQ_i(0)$.
  \State Set $p_j(i)=p'_j(x_i)$ for $j\in[4]$. Set $\eta_i=0$ if $x_i=1$ and $\eta_i=\min\{\eta_{i-1}+1,2\}$ otherwise.
\EndFor
\State Set $\bm x_{[N-w+1,N]}=\operatorname{rep}_w(J_{N-w})$.
\State \Return $\operatorname{enc}_1(\bm u)=\bm x$.
\end{algorithmic}
\end{algorithm}

\begin{lemma}\label{lem:prepared}
Algorithm \ref{alg:prefix} defines an injection
$\operatorname{enc}_1:\Sigma^{N-1}\to\mathcal A_{2,N}$ and runs in
$O(N)$ time. Given $\bm x\in\Sigma^N$, we can in $O(N)$ time recover
the unique $\bm u$ with $\operatorname{enc}_1(\bm u)=\bm x$
or determine that no such $\bm u$ exists.
\end{lemma}
\begin{IEEEproof}
\emph{Rounding error.}
For $0\le t<\delta$, the recursion for $k_t$ gives
$0\le k_{t+1}/\xi-k_t<1$. Using $k_\delta=4096\cdot2^w$, we obtain
\begin{equation*}
0\le4096\cdot2^w\xi^{t-\delta}-k_t
=\sum_{r=t}^{\delta-1}\xi^{t-r}\left(\frac{k_{r+1}}{\xi}-k_r\right)
<\sum_{r=t}^{\delta-1}\xi^{t-r}<\frac{\xi}{\xi-1}.
\end{equation*}
Consequently,
\begin{equation*}
0\le 2^w\xi^{t-\delta}-\theta(t)
=\frac{4096\cdot2^w\xi^{t-\delta}-k_t}{4096}
+\left(\frac{k_t}{4096}-\left\lfloor\frac{k_t}{4096}\right\rfloor\right)
<\frac{\xi}{4096(\xi-1)}+1<2,
\end{equation*}
which proves \eqref{eq:rounding}.

\emph{Verification of (i)--(iii).}
For (i), substituting $p_j(0)=0$ for $j\in[4]$ and
$c=4(\theta(0)+4)$ into \eqref{eq:capacity} gives
$Q_0\ge2^w-4(N-w+1)\theta(0)-16(N-w)$.
As $\theta(0)\le2^w\xi^{-\delta}$, $\xi^\delta\ge2^{5h/4}$,
$N-w+1\le2^h$, and $w=h+7$, we have
\begin{equation*}
\frac{Q_0}{2^w}
\ge1-4(N-w+1)\xi^{-\delta}-\frac{16(N-w)}{2^w}
\ge1-4\cdot2^{-h/4}-\frac18>\frac12 ,
\end{equation*}
where $h\ge14$. At $i=N-w$, \eqref{eq:capacity} gives $Q_{N-w}\le2^w$.

For (ii), the inequality holds if $Q_{i-1}=0$.
If $Q_{i-1}>0$, then $\theta(p_j(i-1))<2^w$ and hence
$p_j(i-1)<\delta$ for all $j\in[4]$.
Using \eqref{eq:capacity} and the bound on the average deduction, we obtain
\begin{align*}
\frac{Q_i(0)+Q_i(1)}2
&\ge 2^w-\frac12\sum_{b\in\Sigma}\sum_{j=1}^4\theta(p'_j(b))-(N-w-i)c\\
&\ge 2^w-\sum_{j=1}^4\theta(p_j(i-1))-c-(N-w-i)c\\
&=2^w-\sum_{j=1}^4\theta(p_j(i-1))-(N-w-i+1)c=Q_{i-1}.
\end{align*}
For (iii), if $p_j(i)\ge\delta$ for some $j\in[4]$, then
$\theta(p_j(i))=2^w$, so \eqref{eq:capacity} gives $Q_i=0$.

\emph{Local balance.}
Initially, $0\le J_0<2^{w-1}\le Q_0$. Suppose $0\le J_{i-1}<Q_{i-1}$.
By (ii), $0\le J=2J_{i-1}+u_{w+i-1}<2Q_{i-1}\le Q_i(0)+Q_i(1)$.
For $x_i=0$, we have $0\le J_i=J<Q_i(0)$.
For $x_i=1$, we have $0\le J_i=J-Q_i(0)<Q_i(1)$.
Thus $0\le J_i<Q_i$ at every step. By (iii), $p_j(i)<\delta$
for all $i\in[N-w]$ and $j\in[4]$. Lemma \ref{lem:admsize}(i)
gives $\bm x\in\mathcal A_{2,N}$, and (i) gives $J_{N-w}<2^w$.

\emph{Computing $\operatorname{enc}_1^{-1}$.}
For each $i\in[N-w]$, the prefix $\bm x_{[1,i-1]}$ determines
$Q_i(0)$ even if $x_i=1$. Scan $\bm x_{[1,N-w]}$ from left to right
and record all $Q_i(0)$ and $Q_i=Q_i(x_i)$, together with $Q_0$.
Read $J_{N-w}$ from $\operatorname{rep}_w(J_{N-w})=\bm x_{[N-w+1,N]}$.
If $J_{N-w}\ge Q_{N-w}$, the inverse is undefined.

For $i=N-w,\ldots,1$, set $J=J_i+x_iQ_i(0)$.
As $J=2J_{i-1}+u_{w+i-1}$ in Algorithm \ref{alg:prefix},
we obtain $u_{w+i-1}=J\bmod2$ and $J_{i-1}=\lfloor J/2\rfloor$.
If $J_{i-1}\ge Q_{i-1}$ at any step or $J_0\ge2^{w-1}$, the inverse
is undefined. Otherwise, set $\bm u_{[1,w-1]}=\operatorname{rep}_{w-1}(J_0)$.
For an encoded sequence, each step uniquely recovers the preceding
pair and the bit read at that step. This proves injectivity and
recovers all $(w-1)+(N-w)=K$ bits. For an arbitrary input, return
$\bm u$ if $\operatorname{enc}_1(\bm u)=\bm x$ and declare the
inverse undefined otherwise.

\emph{Running time.}
Tabulating $\theta$ takes $O(\delta)=O(h)$ time, and each scan takes
$O(1)$ time per bit. As $h<N$, both $\operatorname{enc}_1$ and its
inverse take $O(N)$ time, including the final verification.
\end{IEEEproof}

\subsubsection{The Suffix Encoder}
Suppose $\bm z$ is received after at most two edits. If $\bm z_{[1,N]}=\bm x$, then $\bm u=\operatorname{enc}_1^{-1}(\bm z_{[1,N]})$.
Otherwise, at least one edit affects the prefix, leaving at most
one edit elsewhere. We thus protect $\Psi(\bm x)$ with the following
systematic encoder.

\begin{lemma}[{\cite[Theorem~1 and Sec.~II-C, Encoder~L]{cai_single_edit}}]\label{lem:oneleft}
Let $v$ and $m=v-\lceil\log v\rceil-1$ be positive integers and set
$\mathcal P_v\triangleq\{2^i:0\le i<\lceil\log v\rceil\}\cup\{v\}$.
There exists a systematic encoder
$\operatorname{enc}_{2,v}:\Sigma^m\to\Sigma^v$ that runs in $O(v)$ time
and whose image corrects a single edit.
For any $\bm a\in\Sigma^m$, the codeword $\bm t=\operatorname{enc}_{2,v}(\bm a)$ satisfies
$\bm t_{[v]\setminus\mathcal P_v}=\bm a$ and $\operatorname{VT}^{(1)}(\bm t)\equiv0\pmod{2v}$.
\end{lemma}
We use Encoder~L in \cite[Sec.~II-C]{cai_single_edit} with residue zero
for both encoding and verification.
For $m$ as in Theorem \ref{the:binary} and any tuple $\bm s$ in the
ranges given in Construction \ref{con:bchecks}, define
\begin{equation*}
\operatorname{rep}(\bm s)\triangleq
\operatorname{rep}_{m-2b}\!\left(
\bigl(\bigl((5s_1+s_2)(4n+1)+\beta_1\bigr)(4n^2+1)+\beta_2\bigr)(8n+9)+\beta_3
\right)\bm t_0\bm t_1 .
\end{equation*}
Thus $\operatorname{rep}(\bm s)\in\Sigma^m$. The decoder reads $\bm t_0,\bm t_1$ from the last $2b$ bits.
The first $m-2b$ bits must represent an integer less than $25(4n+1)(4n^2+1)(8n+9)$.
Successive division by $8n+9$, $4n^2+1$, $4n+1$, and $5$ yields
the remainders $\beta_3,\beta_2,\beta_1,s_2$ and the final quotient $s_1$.

\subsubsection{The Two-Edit Correcting Encoder}
For $\bm x=\operatorname{enc}_1(\bm u)$, append $p=N_1(\bm x)\bmod2$ so that $N_1(\bm x p)\equiv0\pmod2$.
The marker $01001$ separates $\bm x p$ from $\bm t$.

With $m$ as in Theorem \ref{the:binary}, set
$v\triangleq\min\{i\ge1:i-\lceil\log i\rceil-1\ge m\}$, $N=n-v-6$, and $K=N-1$.
By the minimality of $v$,
$v-1-\lceil\log(v-1)\rceil-1<m\le v-\lceil\log v\rceil-1$.
The bounds differ by at most one, so
$m=v-\lceil\log v\rceil-1$, as required in Lemma \ref{lem:oneleft}.
We need $2D<N$, or equivalently, $2D+v+6<n$.
To verify this for all sufficiently large $n$, note that
$25(4n+1)(4n^2+1)(8n+9)<2^{13}n^4$ and $80\cdot690^6<2^{63}$.
The expression for $m$ in Theorem \ref{the:binary} then yields
$m\le4h+139+12\lceil\log h\rceil$. For $h\ge14$, $\lceil\log h\rceil\le h-10$ and $\lceil\log(20h)\rceil\le h$,
so $m\le16h+19\le20h-\lceil\log(20h)\rceil-1$. Hence $v\le20h$ and $2D+v+6\le710h+6=O(\log n)$.

\begin{algorithm}[H]
\caption{Binary two-edit correcting encoder $\operatorname{Enc}$}\label{alg:twosenc}
\begin{algorithmic}[1]
\Require $\begin{aligned}[t]
&\bm u\in\Sigma^K,\quad n,\quad h=\lceil\log n\rceil,\quad w=h+7,\quad D=345h,\quad m\ \text{as in Theorem~\ref{the:binary}},\\
&v=\min\{i\ge1:i-\lceil\log i\rceil-1\ge m\},\quad N=n-v-6>2D,\quad K=N-1.
\end{aligned}$
\Ensure $\operatorname{Enc}(\bm u)\in\Sigma^n$.
\State Compute $\bm x=\operatorname{enc}_1(\bm u)\in\mathcal A_{2,N}$ by Algorithm \ref{alg:prefix}.
\State Set $\bm a=\operatorname{rep}(\Psi(\bm x))\in\Sigma^m$ and compute $\bm t=\operatorname{enc}_{2,v}(\bm a)\in\Sigma^v$.
\State \Return $\operatorname{Enc}(\bm u)=\bm x\,(N_1(\bm x)\bmod2)\,01001\,\bm t\in\Sigma^n$.
\end{algorithmic}
\end{algorithm}

In an alignment, $(i,j)$ indicates that $i$ bits of the first sequence
and $j$ bits of the second have been read.
The next point is $(i+1,j)$, $(i,j+1)$, or $(i+1,j+1)$.
We show that an alignment of cost at most four passes through
$(N+1+k,N+1+k)$ for some $k\in[0,5]$, with $k$ bits of the marker $01001$ read in each row.

\begin{lemma}\label{lem:marker}
Let $\bm x,\widehat{\bm x}\in\Sigma^{N+1}$ and $\bm t,\widehat{\bm t}\in\Sigma^v$. If $d_E(\bm x\,01001\,\bm t,\widehat{\bm x}\,01001\,\widehat{\bm t})\le4$, then
\begin{equation*}
d_E(\bm x,\widehat{\bm x})+d_E(\bm t,\widehat{\bm t})
\le d_E(\bm x\,01001\,\bm t,\widehat{\bm x}\,01001\,\widehat{\bm t}).
\end{equation*}
\end{lemma}
\Needspace{6\baselineskip}
\begin{IEEEproof}
Fix an alignment of minimum cost and set $c=N+1$.
Both sequences have length $c+5+v$, so each row has the same
number $s$ of gaps, with $2s\le4$. Thus $|j-i|\le s\le2$.
We claim that the alignment contains $(c+k,c+k)$ for some $k\in[0,5]$.

Suppose otherwise. Then $i\ne j$ whenever $i\in[c,c+5]$ or $j\in[c,c+5]$.
These parts of the alignment overlap, as $i=c+2$ implies $j\in[c,c+4]$.
Since $j-i$ changes by at most one per step, its sign is constant on
their union. Interchanging the rows if necessary, assume $1\le j-i\le s$ there.

If $s=1$, then $j-i=1$ throughout this part. Thus $0100$ in the first row
aligns with $1001$ in the second, at a total cost of at least
$2s+d_{\mathrm H}(0100,1001)=2+3>4$.
If $s=2$, the four gaps preclude substitutions. Just before reading
the second bit of $01001$ in the first row, we have $i=c+1$ and $j\in\{c+2,c+3\}$.
The next bits are $1$ and $0$, respectively, so the $1$ must align with a gap.
To keep $j-i>0$, we must have $j=c+3$, and the step ends at $(c+2,c+3)$.
\revadd{By the time $j-i$ reaches $2$, both steps that increase
$j-i$ have been used.}
Thus $j-i=1$ until $i=c+4$, aligning the fourth bit $0$ with the fifth bit $1$,
a contradiction.

Cut the alignment at $(c+k,c+k)$ into two parts of costs $d_1$ and $d_2$.
Each part aligns two sequences of equal length.
Applying Lemma \ref{lem:restrict} to the first $N+1$ bits of the left part
and the last $v$ bits of the right part gives
$d_E(\bm x,\widehat{\bm x})\le d_1$ and $d_E(\bm t,\widehat{\bm t})\le d_2$. By minimality,
$d_1+d_2=d_E(\bm x\,01001\,\bm t,\widehat{\bm x}\,01001\,\widehat{\bm t})$.
\end{IEEEproof}
\begin{theorem}\label{the:enc}
With the parameters in Algorithm \ref{alg:twosenc},
$\mathcal C_{\rm 2E}\triangleq\operatorname{Enc}(\Sigma^K)$ is a binary two-edit correcting code with
$n-K=v+7=4\log n+13\log\log n+O(1)$ bits of redundancy.
The encoder is deterministic with worst-case running time $O(n)$,
including preprocessing.
\end{theorem}
\begin{IEEEproof}
\emph{Two-edit correction.}
Suppose that $\bm z\in\mathcal B_2(\operatorname{Enc}(\bm u))
\cap\mathcal B_2(\operatorname{Enc}(\widehat{\bm u}))$ for $\bm u,\widehat{\bm u}\in\Sigma^K$.
Write $\operatorname{Enc}(\bm u)=\bm x\,p\,01001\,\bm t$ and $\operatorname{Enc}(\widehat{\bm u})=\widehat{\bm x}\,\widehat p\,01001\,\widehat{\bm t}$,
where $p=N_1(\bm x)\bmod2$ and $\widehat p=N_1(\widehat{\bm x})\bmod2$.
By the triangle inequality and Lemma \ref{lem:marker},
\begin{equation}\label{eq:splitdistance}
d_E(\bm x p,\widehat{\bm x}\widehat p)+d_E(\bm t,\widehat{\bm t})
\le d_E(\operatorname{Enc}(\bm u),\operatorname{Enc}(\widehat{\bm u}))\le4 .
\end{equation}
Assume that $\bm x\ne\widehat{\bm x}$. As $|\bm x p|=|\widehat{\bm x}\widehat p|$ and $N_1(\bm x p)\equiv N_1(\widehat{\bm x}\widehat p)\equiv0\pmod2$,
a single substitution cannot transform $\bm x p$ into $\widehat{\bm x}\widehat p$.
Hence $d_E(\bm x p,\widehat{\bm x}\widehat p)\ge2$.
By Lemma \ref{lem:restrict} and \eqref{eq:splitdistance}, $d_E(\bm x,\widehat{\bm x})\le d_E(\bm x p,\widehat{\bm x}\widehat p)\le4$.
Since $\bm x\in\mathcal A_{2,N}$, Theorem \ref{the:binary} implies $\Psi(\bm x)\ne\Psi(\widehat{\bm x})$.
Thus $\bm t\ne\widehat{\bm t}$ and $d_E(\bm t,\widehat{\bm t})\ge3$ by Lemma \ref{lem:oneleft},
contradicting \eqref{eq:splitdistance} as $2+3>4$.
Hence $\bm x=\widehat{\bm x}$ and $\bm u=\widehat{\bm u}$ by Lemma \ref{lem:prepared}.

\emph{Redundancy.}
By Lemma \ref{lem:prepared}, $|\mathcal C_{\rm 2E}|=2^K$.
The choice of $v$ implies $v=m+\lceil\log v\rceil+1$.
By Theorem \ref{the:binary}, $m=\Theta(\log n)$.
Thus $m\le v\le20h$ yields $\lceil\log v\rceil=\log\log n+O(1)$ and $\rho(\mathcal C_{\rm 2E})=n-K=v+7=m+\lceil\log v\rceil+8
=4\log n+13\log\log n+O(1)$.

\emph{Running time.}
We compute $h$ and $m$ by successive doubling and find $v$ by testing
$i=1,\ldots,v$. As $v\le20h$ and each $\lceil\log i\rceil$ takes $O(h)$
time to compute, all parameters are obtained in $O(h^2)$ time.
By Lemmas~\ref{lem:prepared} and~\ref{lem:oneleft}, $\operatorname{enc}_1$
and $\operatorname{enc}_{2,v}$ take $O(N)$ and $O(v)$ time, respectively.
One scan gives $s_1,s_2,\beta_1,\beta_2,\beta_3$, while \eqref{eq:phi}
and \eqref{eq:pieces} give $F_0(\bm x)$ and $F_1(\bm x)$ in
$O(\sum_{j=1}^t|I_j|)=O(N)$ time.
Thus the encoding complexity is $O(h^2+N+v)=O(n)$.
\end{IEEEproof}

\subsection{Decoding}\label{sec:decoding}
For $\bm u\in\Sigma^K$, let $\bm y=\operatorname{Enc}(\bm u)=\bm x\,p\,01001\,\bm t\in\Sigma^n$,
where $p=N_1(\bm x)\bmod2$. Suppose $\bm z\in\mathcal B_2(\bm y)$ is received and set $n'=|\bm z|$.
Given $\bm z$ and $n$, the decoder tries $\widehat{\bm u}=\operatorname{enc}_1^{-1}(\bm z_{[1,N]})$.
If the inverse exists and $d_E(\operatorname{Enc}(\widehat{\bm u}),\bm z)\le2$,
it returns $\widehat{\bm u}$. Otherwise, $\bm z_{[1,N]}\ne\bm x$,
and the decoder considers all possible lengths of the received prefix.

A cut after $j$ bits is \emph{correct} if an alignment of $\bm y$ and $\bm z$ of cost
at most two passes through $(N,j)$. The two parts cost at least
$|j-N|$ and $|(n'-j)-(n-N)|$, respectively.
For each $j\in\mathcal J\triangleq\{j\in[0,n']:|j-N|+|(n'-j)-(n-N)|\le2\}$,
set $\bm x'=\bm z_{[1,j]}$ and $\bm t'=\bm z_{[j+7,n']}$.
If the initial test fails, then for every correct cut we have
$\bm x'\ne\bm x$ and hence $d_E(\bm x,\bm x')\ge1$. This leaves at
most one edit in $p\,01001\,\bm t$. Consequently, skipping the six
bits immediately following the cut gives $\bm t'\in\mathcal B_1(\bm t)$
even if the edit changes the length of $p\,01001$.
We thus seek $\widehat{\bm s}$ such that $\operatorname{enc}_{2,v}(\operatorname{rep}(\widehat{\bm s}))
\in\mathcal B_1(\bm t')$.

Given such a tuple $\widehat{\bm s}$, we use $\mathcal B_2(\bm x')=\bigcup_{\bm z'\in\mathcal B_1(\bm x')}
\mathcal B_1(\bm z')$ to recover $\bm x$.
For each $\bm z'\in\mathcal B_1(\bm x')$ with $|\bm z'|\in[N-1,N+1]$, we use $\widehat s_1$ and $\widehat\beta_1$ to find a candidate
$\widehat{\bm x}\in\Sigma^N\cap\mathcal B_1(\bm z')$ and check whether $\Psi(\widehat{\bm x})=\widehat{\bm s}$.

\emph{Preprocessing.}
To avoid scanning $\widehat{\bm x}$ for every $\bm z'$, preprocess $\bm x'$ once per cut.
For each $a\in\Sigma$, list the positions $i$ with $x'_i=a$ in increasing order.
For $0\le u\le j$, store the prefix sums
$\sum_{i=1}^u i^kx'_i$ for $k=0,1,2$, $\sum_{i=1}^u i^k\bm g(\bm x')_i$ for $k=0,1$, and $\sum_{i=1}^u i^k\psi(\bm x')_i$ for $k=0,1,2,3$.

To evaluate $F_0(\widehat{\bm x})$ and $F_1(\widehat{\bm x})$, recall that
$t=\lfloor N/D\rfloor$, $I_k=[(k-1)D+1,kD]$ for $k\in[t-1]$, and $I_t=[(t-1)D+1,N]$.
As $d_E(\bm x',\bm z')\le1$ and $d_E(\bm z',\widehat{\bm x})\le1$, each of $\bm z'$ and $\widehat{\bm x}$ consists of at most
three substrings of $\bm x'$ and at most two individual bits.
For a copy of $\bm x'_{[\alpha,\beta]}$ at $[\alpha+s,\beta+s]$, store $[\alpha,\beta]$ and the shift $s\in[-2,2]$.
Store each inserted or substituted bit separately.
Each edit thus takes $O(1)$ time.
For $e=0,1$ and $s\in[-2,2]$, write $I_k-s=\{i-s:i\in I_k\}$ and store
\begin{equation*}
\pi_{e,s}(u)\triangleq
\bigoplus_{\substack{1\le k\le u,\ k\equiv e\pmod2\\ I_k-s\subseteq[j]}}
\operatorname{rep}_b\bigl(\varphi(\bm x'_{I_k-s})\bigr),
\end{equation*}
where $0\le u\le t-1$ and an empty XOR is $0^b$.

For a copy $\widehat{\bm x}_{[\alpha+s,\beta+s]}=\bm x'_{[\alpha,\beta]}$ and $k\in[t-1]$,
we have $I_k\subseteq[\alpha+s,\beta+s]$ if and only if
$(k-1)D+1\ge\alpha+s$ and $kD\le\beta+s$.
If $[k_1,k_2]=[t-1]\cap[1+\lceil(\alpha+s-1)/D\rceil,
\lfloor(\beta+s)/D\rfloor]\ne\emptyset$, then
\begin{equation*}
\bigoplus_{\substack{k\in[k_1,k_2]\\k\equiv e\pmod2}}
\operatorname{rep}_b\bigl(\varphi(\widehat{\bm x}^{(D,k)})\bigr)
=\bigoplus_{\substack{k\in[k_1,k_2]\\k\equiv e\pmod2}}
\operatorname{rep}_b\bigl(\varphi(\bm x'_{I_k-s})\bigr)
=\pi_{e,s}(k_2)\oplus\pi_{e,s}(k_1-1).
\end{equation*}
For $k<t$, each block outside these ranges crosses a boundary
between pieces of $\widehat{\bm x}$, as $D>1$ and each inserted or substituted bit
forms a separate piece. A boundary after position $p$ lies strictly
inside one of the first $t-1$ blocks if and only if $p<(t-1)D$ and $D\nmid p$.
In this case, $k=\lceil p/D\rceil$.
For each distinct index $k$ so obtained and for $k=t$,
include $\operatorname{rep}_b(\varphi(\widehat{\bm x}^{(D,k)}))$ once in $F_{k\bmod2}(\widehat{\bm x})$.

For each $j$, we apply $\operatorname{enc}_1^{-1}$ only to the first
$\widehat{\bm x}$ satisfying $\Psi(\widehat{\bm x})=\widehat{\bm s}$.
If the initial test fails and the cut is correct, then
$\widehat{\bm s}=\Psi(\bm x)$ and $d_E(\widehat{\bm x},\bm x)\le2+2=4$.
Theorem \ref{the:binary} therefore gives $\widehat{\bm x}=\bm x$.

\begin{algorithm}[!ht]
\caption{Binary two-edit correcting decoder $\operatorname{Dec}$}\label{alg:twosdec}
\begin{algorithmic}[1]
\Require $\bm z\in\Sigma^{n'}$, $n'=|\bm z|$, and the codeword length $n$.
\Ensure $\operatorname{Dec}(\bm z)=\bm u\in\Sigma^K$ if $d_E(\operatorname{Enc}(\bm u),\bm z)\le2$, or \textbf{reject} if no such $\bm u$ exists.
\State Compute $h,w,D,m,v,N,K$ from $n$ as in Algorithm \ref{alg:twosenc}. If $n'\notin[n-2,n+2]$, \Return \textbf{reject}.
\State Try $\widehat{\bm u}=\operatorname{enc}_1^{-1}(\bm z_{[1,N]})$. If it exists and $d_E(\operatorname{Enc}(\widehat{\bm u}),\bm z)\le2$, \Return $\widehat{\bm u}$.
\State If $n'=n-2$ (two deletions), set $\mathcal J=\{N-2,N-1,N\}$.
\State If $n'=n-1$ (one deletion and at most one substitution), set $\mathcal J=\{N-1,N\}$.
\State If $n'=n$ (at most two substitutions or one deletion and one insertion), set $\mathcal J=\{N-1,N,N+1\}$.
\State If $n'=n+1$ (one insertion and at most one substitution), set $\mathcal J=\{N,N+1\}$.
\State If $n'=n+2$ (two insertions), set $\mathcal J=\{N,N+1,N+2\}$.
\For{$j\in\mathcal J$ in increasing order}
  \State Set $\bm x'=\bm z_{[1,j]}\in\Sigma^j$ and $\bm t'=\bm z_{[j+7,n']}\in\Sigma^{n'-j-6}$.
  \State For each $\widehat{\bm t}\in\Sigma^v\cap\mathcal B_1(\bm t')$, set $\widehat{\bm a}=\widehat{\bm t}_{[v]\setminus\mathcal P_v}\in\Sigma^m$.
  \State Keep $\widehat{\bm a}$ only if $\operatorname{enc}_{2,v}(\widehat{\bm a})=\widehat{\bm t}$ and $\widehat{\bm a}=\operatorname{rep}(\widehat{\bm s})$ for a valid tuple $\widehat{\bm s}$. If none remains, skip $j$.
  \State Read $\widehat s_1,\widehat\beta_1$ from $\widehat{\bm s}$. Prepare the position lists, prefix sums, and $\pi_{e,s}(u)$ for $\bm x'$ as above.
  \For{$\bm z'\in\mathcal B_1(\bm x')$ with $|\bm z'|\in[N-1,N+1]$}
    \State Set $\Delta^{(1)}=(\widehat\beta_1-\operatorname{VT}^{(1)}(\bm z'))\bmod(4n+1)$. If $\Delta^{(1)}>N+1$, subtract $4n+1$. If $\Delta^{(1)}<-N-1$, skip $\bm z'$.
    \If{$|\bm z'|=N$ and $\Delta^{(1)}=0$}
      \State Set $\widehat{\bm x}=\bm z'$.
    \ElsIf{$|\bm z'|=N$}
      \State Set $i=|\Delta^{(1)}|$. If $i\notin[N]$, skip $\bm z'$. If $\Delta^{(1)}\ne i(\overline{z'_i}-z'_i)$, skip $\bm z'$.
      \State Set $\widehat{\bm x}=\bm z'_{[1,i-1]}\overline{z'_i}\bm z'_{[i+1,N]}$.
    \Else
      \State If $|\bm z'|=N-1$, set $a=(\widehat s_1-N_1(\bm z'))\bmod5$. Otherwise\revadd{,} set $a=(N_1(\bm z')-\widehat s_1)\bmod5$.
      \State If $a\notin\Sigma$, skip $\bm z'$.
      \State If $|\bm z'|=N-1$, set $u=(\bar a-a)(N_1(\bm z')+a-\Delta^{(1)})$. Otherwise\revadd{,} set $u=(\bar a-a)(N_1(\bm z')+\Delta^{(1)})$.
      \State If $u\notin[0,N_{\bar a}(\bm z')]$, skip $\bm z'$. If $u=0$, set $i=0$. Otherwise\revadd{,} use the lists to find the position $i$ of the $u$th $\bar a$ in $\bm z'$.
      \If{$|\bm z'|=N-1$}
        \State Insert $a$ after $i$ bits by setting $\widehat{\bm x}=\bm z'_{[1,i]}a\bm z'_{[i+1,N-1]}$.
      \Else
        \State If $i>N$, skip $\bm z'$. If $z'_{i+1}\ne a$, skip $\bm z'$. Otherwise\revadd{,} delete $z'_{i+1}$ to obtain $\widehat{\bm x}=\bm z'_{[1,i]}\bm z'_{[i+2,N+1]}$.
      \EndIf
    \EndIf
    \State If $\Psi(\widehat{\bm x})\ne\widehat{\bm s}$, skip $\bm z'$.
    \State Try $\widehat{\bm u}=\operatorname{enc}_1^{-1}(\widehat{\bm x})$. If it exists and $d_E(\operatorname{Enc}(\widehat{\bm u}),\bm z)\le2$, \Return $\widehat{\bm u}$.
    \State Exit the inner loop and continue with the next $j$.
  \EndFor
\EndFor
\State \Return \textbf{reject}.
\end{algorithmic}
\end{algorithm}

\begin{theorem}\label{the:main}
For every $\bm u\in\Sigma^K$ and $\bm z\in\mathcal B_2(\operatorname{Enc}(\bm u))$,
Algorithm \ref{alg:twosdec} yields $\operatorname{Dec}(\bm z)=\bm u$.
The decoder is deterministic with worst-case running time $O(n)$,
including preprocessing.
\end{theorem}

\begin{IEEEproof}
By Theorem \ref{the:enc}, any $\widehat{\bm u}$ with
$d_E(\operatorname{Enc}(\widehat{\bm u}),\bm z)\le2$ equals $\bm u$.
We show that Algorithm \ref{alg:twosdec} recovers this message.

\emph{Recovering the suffix.}
Fix an alignment of $\bm y$ and $\bm z$ of cost at most two.
Let $(N,j)$ denote the point just after the column containing
$x_N$. For $\bm x'=\bm z_{[1,j]}$, we have
$|j-N|+|(n'-j)-(n-N)|\le d_E(\bm x,\bm x')
+d_E(p\,01001\,\bm t,\bm z_{[j+1,n']})\le2$.
Thus $j\in\mathcal J$, and the cut after $j$ bits is correct.
If $\bm x'=\bm x$, then $j=N$ and the initial test returns
$\operatorname{enc}_1^{-1}(\bm z_{[1,N]})=\bm u$.
If this test fails, then $d_E(\bm x,\bm x')\ge1$ and hence
$d_E(p\,01001\,\bm t,\bm z_{[j+1,n']})\le2-d_E(\bm x,\bm x')\le1$.

Set $\bm t'=\bm z_{[j+7,n']}$. If $p\,01001$ is
unchanged, then $\bm t'\in\mathcal B_1(\bm t)$.
A substitution, deletion, or insertion in $p\,01001$ yields
$\bm t'=\bm t$, $\bm t_{[2,v]}$, or $a\bm t$ for some $a\in\Sigma$,
respectively. In each case, $\bm t\in\Sigma^v\cap\mathcal B_1(\bm t')$.
As $\bm t$ passes both tests and Lemma \ref{lem:oneleft} allows
at most one codeword in $\mathcal B_1(\bm t')$, we have
$\widehat{\bm t}=\bm t$. Consequently,
$\operatorname{rep}(\widehat{\bm s})
=\bm t_{[v]\setminus\mathcal P_v}
=\operatorname{rep}(\Psi(\bm x))$, implying $\widehat{\bm s}=\Psi(\bm x)$.

\emph{Recovering the prefix.}
Since $\bm x\in\mathcal B_2(\bm x')
=\bigcup_{\bm z'\in\mathcal B_1(\bm x')}\mathcal B_1(\bm z')$,
there exists $\bm z'\in\mathcal B_1(\bm x')$ such that
$\bm x\in\mathcal B_1(\bm z')$. For this $\bm z'$, we have
$\bigl||\bm z'|-N\bigr|\le d_E(\bm x,\bm z')\le1$.
By Lemma \ref{lem:editmom}, applied to the longer sequence
in the case of a deletion or an insertion,
$|\operatorname{VT}^{(1)}(\bm x)-\operatorname{VT}^{(1)}(\bm z')|
\le\max\{N,|\bm z'|\}\le N+1$.
Since $4n+1>2(N+1)$, at most one $\Delta^{(1)}\in[-N-1,N+1]$ satisfies
\begin{equation}\label{eq:remaining}
\Delta^{(1)}\equiv\widehat\beta_1-\operatorname{VT}^{(1)}(\bm z')\pmod{4n+1}.
\end{equation}
It suffices to check the least nonnegative residue and that residue minus $4n+1$.
Since $\widehat\beta_1=\operatorname{VT}^{(1)}(\bm x)\bmod(4n+1)$,
\eqref{eq:remaining} yields
$\Delta^{(1)}=\operatorname{VT}^{(1)}(\bm x)-\operatorname{VT}^{(1)}(\bm z')$.
For $|\bm z'|=N$, we have $d_{\rm H}(\bm x,\bm z')\le1$.
When $\bm x=\bm z'$, $\Delta^{(1)}=0$. Otherwise,
$\bm x=\bm z'_{[1,i-1]}\overline{z'_i}\bm z'_{[i+1,N]}$
and $\Delta^{(1)}=i(\overline{z'_i}-z'_i)$, so $i=|\Delta^{(1)}|$.

When $|\bm z'|=N-1$, inserting $a$ gives $N_1(\bm x)=N_1(\bm z')+a$,
so $a=(\widehat s_1-N_1(\bm z'))\bmod5$. When $|\bm z'|=N+1$,
deleting $a$ gives $N_1(\bm x)=N_1(\bm z')-a$, so
$a=(N_1(\bm z')-\widehat s_1)\bmod5$.
To locate the edit, suppose that we insert $a$ after $i$ bits of $\bm z'$
or delete $z'_{i+1}=a$. Then the position sum changes by
\begin{equation*}
\Delta^{(1)}=\begin{cases}
(i+1)a+\sum_{k=i+1}^{N-1}z'_k=(i+1)a+N_1(\bm z')-N_1(\bm z'_{[1,i]}),&|\bm z'|=N-1,\\
-(i+1)a-\sum_{k=i+2}^{N+1}z'_k=-ia-N_1(\bm z')+N_1(\bm z'_{[1,i]}),&|\bm z'|=N+1.
\end{cases}
\end{equation*}
Since $N_1(\bm z'_{[1,i]})-ia=(\bar a-a)N_{\bar a}(\bm z'_{[1,i]})$
and $(\bar a-a)^2=1$, we obtain
\begin{equation}\label{eq:opposite}
u=N_{\bar a}(\bm z'_{[1,i]})=
\begin{cases}
(\bar a-a)(N_1(\bm z')+a-\Delta^{(1)}),&|\bm z'|=N-1,\\
(\bar a-a)(N_1(\bm z')+\Delta^{(1)}),&|\bm z'|=N+1 .
\end{cases}
\end{equation}
Thus $u$ determines the edit position up to a run of $a$'s.
For $u>0$, the $u$th $\bar a$ in $\bm z'$ occurs at
$i=\min\{k\in[0,|\bm z'|]:N_{\bar a}(\bm z'_{[1,k]})=u\}$.
When $u=0$, the minimum is $i=0$.
For any other solution $i'>i$ of \eqref{eq:opposite}, we have
$N_{\bar a}(\bm z'_{[i+1,i']})=u-u=0$, so
$\bm z'_{[i+1,i']}=a^{i'-i}$. If $|\bm z'|=N-1$, then
$\bm z'_{[1,i]}a\bm z'_{[i+1,N-1]}
=\bm z'_{[1,i]}a^{i'-i+1}\bm z'_{[i'+1,N-1]}
=\bm z'_{[1,i']}a\bm z'_{[i'+1,N-1]}$.
If $|\bm z'|=N+1$, $i'\le N$, and $z'_{i'+1}=a$, then
$\bm z'_{[i+1,i'+1]}=a^{i'-i+1}$, so $z'_{i+1}=a$ and
$\bm z'_{[1,i]}\bm z'_{[i+2,N+1]}=\bm z'_{[1,i']}\bm z'_{[i'+2,N+1]}$.

It remains to show that the inner loop cannot stop at another
prefix for this $j$. For any
$\bm z'\in\mathcal B_1(\bm x')$ and
$\widehat{\bm x}\in\Sigma^N\cap\mathcal B_1(\bm z')$, we have
$d_E(\widehat{\bm x},\bm x)\le d_E(\widehat{\bm x},\bm z')
+d_E(\bm z',\bm x')+d_E(\bm x',\bm x)\le1+1+2=4$.
As $\bm x\in\mathcal A_{2,N}$, Theorem \ref{the:binary} implies
$\widehat{\bm x}=\bm x$ whenever
$\Psi(\widehat{\bm x})=\widehat{\bm s}=\Psi(\bm x)$.
The first match therefore gives
$\operatorname{enc}_1^{-1}(\widehat{\bm x})=\bm u$.

\emph{Running time.}
The length test reads at most $n+3$ bits.
For each $j\in\mathcal J$, testing at most $2v+1$ sequences in
$\Sigma^v\cap\mathcal B_1(\bm t')$ takes $O(v^2)$ time by
Lemma~\ref{lem:oneleft}. One scan of $\bm x'$ gives the position lists
and prefix sums. For each $e,s$, the intervals $I_k-s$ are disjoint,
so tabulating all $\pi_{e,s}$ takes $O(tD)=O(N)$ time.
There are at most $1+j+j+2(j+1)=4j+3$ trials for $\bm z'$.
We show that locating the remaining edit and testing
$\Psi(\widehat{\bm x})=\widehat{\bm s}$ take $O(1)$ time per trial.

For a copy $\bm z'_{[\alpha+s,\beta+s]}=\bm x'_{[\alpha,\beta]}$,
the number of $\bar a$'s is
$N_{\bar a}(\bm x'_{[1,\beta]})-N_{\bar a}(\bm x'_{[1,\alpha-1]})$.
For $u>0$ in \eqref{eq:opposite}, counting $\bar a$'s in at most five
pieces locates the piece containing the $u$th $\bar a$.
If it is the above copy, the rank of this bit in $\bm x'$ is
$N_{\bar a}(\bm x'_{[1,\alpha-1]})+u-N_{\bar a}(\bm z'_{[1,\alpha+s-1]})$.
The position list gives $i-s$, hence $i$. A single-bit piece gives $i$ directly.

For $0\le k\le3$, expanding $(i+s)^k$ gives
\begin{equation}\label{eq:copyshift}
\sum_{i=\alpha}^{\beta}(i+s)^k x'_i
=\sum_{r=0}^k\binom kr s^{k-r}
\left(\sum_{i=1}^{\beta}i^r x'_i-\sum_{i=1}^{\alpha-1}i^r x'_i\right).
\end{equation}
\revadd{Taking $k=0,1$ gives $N_1(\bm z')$ and
$\operatorname{VT}^{(1)}(\bm z')$, while taking $k=0,1,2$
gives $\sum_{i=1}^N i^k\widehat x_i$.}
Within each copy in $\widehat{\bm x}$,
$\bm g(\widehat{\bm x})_{i+s}=\bm g(\bm x')_i$ for $\alpha+2\le i\le\beta$.
\revadd{If $\alpha+2\le\beta$, we apply \eqref{eq:copyshift}
to $\bm g(\bm x')$ on $[\alpha+2,\beta]$ for $k=0,1$.
We evaluate the remaining positions directly, at most two
per copy and one per single-bit piece.} Thus (i), (iii), and (iv) take $O(1)$ time.

For (ii), each copy requires at most two lookups in $\pi_{e,s}$ for
each $e$. We need only compute $\varphi$ on $I_t$ and at most four
blocks that cross a boundary. For any such block
$\bm v=\widehat{\bm x}_{[L,L+l-1]}$ and $k=0,1,2$, we have
\begin{equation}\label{eq:runmom}
\sum_{i=1}^{l+2}i^k r_i(\bm v)
=\sum_{i=1}^{l+2}i^k\sum_{p=1}^{i-1}\psi(\bm v)_p
=\sum_{p=1}^{l+1}\psi(\bm v)_p\sum_{i=p+1}^{l+2}i^k .
\end{equation}
As $\sum_{i=p+1}^{l+2}i^k$ is a polynomial in $p$ of degree at most
three, it suffices to compute $\sum_{p=1}^{l+1}p^r\psi(\bm v)_p$ for
$r=0,1,2,3$. For a copy $\bm v_{[\alpha+s-L+1,\beta+s-L+1]}=\bm x'_{[\alpha,\beta]}$,
we have $\psi(\bm v)_{i+s-L+1}=\psi(\bm x')_i$ for $\alpha<i\le\beta$.
Hence we apply \eqref{eq:copyshift} to $\psi(\bm x')$ with shift $s-L+1$
and compute $\psi(\bm v)_p$ directly at the start of each piece and at
$p=l+1$. By \eqref{eq:runmom} and \eqref{eq:phi}, this gives
$\varphi(\bm v)$ in $O(1)$ time per block.

For each $j$, we apply $\operatorname{enc}_1^{-1}$ and $\operatorname{Enc}$
at most once, in $O(n)$ time by Lemma~\ref{lem:prepared} and
Theorem~\ref{the:enc}. The edit distance test takes $O(n)$ time as
only entries $(i,k)$ with $|i-k|\le2$ are needed.
Including the initial test and using $|\mathcal J|\le3$, we obtain
a total decoding time of $O(h^2+n)+\sum_{j\in\mathcal J}O(v^2+n+4j+3)=O(n)$.
\end{IEEEproof}

The Main Theorem follows from Theorems \ref{the:enc} and \ref{the:main}.

\begin{remark}\label{rem:bitcost}
Both algorithms can be implemented in $O(n\log n)$ bit operations.
We count $O(h)$ bits per memory access, including the address and the data.
Put $r=\lfloor h/4\rfloor$. Each integer has $O(1)$ digits in base $2^r$.
Tabulating all products of two digits reduces multiplication to $O(1)$
lookups, shifts, and additions. The scans and the tests of $\widehat{\bm x}$
use only $O(1)$ divisors, namely constants, $D$, and the moduli in
Construction~\ref{con:bchecks} and \eqref{eq:phi} for $l\in\{D,|I_t|\}$.
For each such divisor $d$, digit $a$, and digit position $i$, we tabulate
$\lfloor a2^{ir}/d\rfloor$ and $a2^{ir}\bmod d$. We add the quotients
and remainders separately. Whenever the sum of two remainders is at least
$d$, we subtract $d$ and increase the quotient by one.
\revadd{For negative operands, we first use their absolute values and
then adjust the signs, quotients, and remainders accordingly.
Since each table entry can be computed using $O(h^2)$ bit operations,
tabulation takes $O(2^{2r}h^2)=o(n)$ bit operations.}
The scans and tests take $O(h)$ bit operations per word operation,
whereas computing the parameters and processing the suffix take
$h^{O(1)}$ bit operations in total. Hence the bound is $O(nh)=O(n\log n)$.
\end{remark}

\section{Conclusion}\label{sec:conclusion}
In this paper, we have constructed binary two-edit correcting codes
with at most $4\log n+12\log\log n+O(1)$ bits of redundancy.
Moreover, we have presented deterministic encoding and unique decoding
algorithms for binary two-edit correcting codes with
$4\log n+13\log\log n+O(1)$ bits of redundancy.
Both algorithms require $O(n)$ word operations or $O(n\log n)$
bit operations. A natural question is whether both encoding and unique decoding can
be performed in $O(n)$ bit operations while retaining the same
redundancy bound. Another interesting problem is to construct binary
two-edit correcting codes with $4\log n+O(1)$ bits of redundancy
and linear-time encoding and unique decoding algorithms.

\end{document}